\documentclass[twoside,a4paper,11pt]{article}
\usepackage[abbrvbib,preprint]{irrj2e}
\usepackage{booktabs,longtable,amsmath,array,placeins}
\usepackage[T1]{fontenc}
\usepackage{lmodern,microtype}
\hypersetup{hidelinks,pdftitle={Evaluation Targets, Source Composition, and Candidate Limits in FEVER Retrieval},pdfauthor={Takahiro Tsuchiya}}
\ShortHeadings{Evaluation Targets and Candidate Limits in FEVER}{Tsuchiya}
\firstpageno{1}
\makeatletter
\g@addto@macro\UrlBreaks{\do\0\do\1\do\2\do\3\do\4\do\5\do\6\do\7\do\8\do\9\do\a\do\b\do\c\do\d\do\e\do\f\do\g\do\h\do\i\do\j\do\k\do\l\do\m\do\n\do\o\do\p\do\q\do\r\do\s\do\t\do\u\do\v\do\w\do\x\do\y\do\z\do\A\do\B\do\C\do\D\do\E\do\F\do\G\do\H\do\I\do\J\do\K\do\L\do\M\do\N\do\O\do\P\do\Q\do\R\do\S\do\T\do\U\do\V\do\W\do\X\do\Y\do\Z}
\makeatother
\begin{document}
\setlength{\tabcolsep}{4.5pt}
\title{Evaluation Targets, Source Composition, and Candidate Limits in FEVER Retrieval}
\author{\name Takahiro Tsuchiya \email t\_tsuchiya@kufs.ac.jp \\
\addr Kyoto University of Foreign Studies, Kyoto, Japan}

\maketitle
\thispagestyle{plain}
\begin{abstract}
When a retrieval system misses evidence, how often can a better ranking help? We evaluate BM25 and MiniLM on FEVER, counting a claim as a success if the top five text windows cover every sentence in at least one annotated evidence set. Across 109,810 training claims with evidence, MiniLM succeeds on 2,478 more claims than BM25. Its advantage comes entirely from the largest group of claims linked by shared pages or repeated text. MiniLM leads by 2,784 claims in that group, while BM25 leads by 306 elsewhere. Combining the two top-50 lists by reciprocal rank fusion yields 9,418 new successes but loses 3,478 relative to BM25. We derive the range of weights for which every window retrieved by both systems outranks every window retrieved by only one. Within this range, 1,972 of the losses are unavoidable. On 13,332 development claims with evidence, reranking the first 50 fused candidates with a cross-encoder raises the number of successes from 5,705 to 7,924. Of the 5,408 remaining failures, at most 718 can be corrected by reranking the same 50 candidates. Restoring discarded candidates could resolve another 547. For the remaining 4,143, even the best five windows from the combined lists cannot supply a complete evidence set.
\end{abstract}

\section{Introduction and related work}
Suppose a claim can be verified with either two sentences from page A or one sentence from page B. One system returns passages from both pages but misses one of the two sentences on A and the crucial sentence on B. A second system retrieves the crucial sentence on B but no passages from A. The first system achieves perfect page recall, yet only the second gives a verifier enough evidence. The FEVER benchmark makes this distinction measurable by recording alternative sets of sentences that support or refute a claim \citep{thorne-etal-2018-fever,thorne-etal-2018-fact}.

The choice of evaluation measure can even reverse the order of two systems. For example, \citet{bai-etal-2024-m3} find that BM25 and DPR-NQ switch places between document and sentence recall on a multi-hop subset, although DPR-NQ leads on both measures overall. Related work compares retrieval at the document and sentence levels \citep{guzman-olivares-etal-2023-enhancing}, examines how systems gather documents across multiple hops \citep{aly-vlachos-2022-natural}, and varies the granularity of the index \citep{chen-etal-2024-dense}. Other studies measure how early a sufficient set appears \citep{alt-etal-2026-user} or link answers to their Wikipedia sources \citep{petroni-etal-2021-kilt}. Here we hold the rankings fixed and ask which claims and sources account for a reversal when the evaluation measure changes.

If each system succeeds on claims the other misses, combining their rankings may improve coverage. Reciprocal rank fusion (RRF) rewards windows that appear in both lists \citep{cormack2009rrf}, and its effectiveness depends on how its parameters are set \citep{bruch2024}. Yet a sentence needed to complete a set may appear in only one list. We derive the conditions under which shared windows fill every output slot and count how many previously successful claims must then fail.

A second opportunity to improve the ranking arises after fusion. A cross-encoder can rescore a shortlist of passages \citep{nogueira2019passage}, often improving retrieval across benchmark collections \citep{thakur2021beir}. Its reach, however, depends on which passages survive the cut. If the two lists together contain a complete set, truncating the merged list may still remove a necessary sentence. If a complete set survives, the reranker may place a necessary sentence below the output cutoff. Distinguishing these cases tells us where a change to the system could help.

We compare the two systems on 145,449 FEVER training claims and 19,998 public development claims. We vary the evaluation measure and source weights, identify losses that persist across fusion weights, and calculate how many claims an ideal ranker could recover at each stage.

On the development set, the cross-encoder recovers evidence for 7,924 of 13,332 eligible claims. Of the 5,408 failures, only 718 admit a successful choice of five from the retained candidates. This fraction falls further when verification requires several sentences.

\section{Data, ranking, and evaluation}
\label{sec:methods}

\subsection{Claims, source groups, and order of analysis}
We evaluate evidence retrieval on claims labeled SUPPORTS or REFUTES. We call these claims \emph{eligible} because each has at least one annotated evidence set. Claims labeled NOT ENOUGH INFO (NEI) enter the separate analysis of verdicts. Table~\ref{tab:counts} gives the counts for each collection.

Claims can draw on the same sources. To identify these links, we connect two claims if they share an annotated page ID or if their texts match after NFKC normalization, case folding, and whitespace normalization. Each connected component groups claims linked directly or through other claims.

The original processing procedure assigned each training component to one of two subsets, \emph{fit} and \emph{check}. Components containing more than one fifth of all training claims went to fit. Of the remaining components, those whose hash was divisible by five went to check and the rest to fit. These names refer to the original partition. Both retrievers use the same settings in both subsets.

\begin{table}[t]
\centering\small
\begin{tabular}{lrrr}
\toprule
Collection or inherited group & All claims & Evidence-bearing & NEI\\
\midrule
Training, all & 145,449 & 109,810 & 35,639\\
\quad Fit & 133,651 & 105,004 & 28,647\\
\quad Check & 11,798 & 4,806 & 6,992\\
Public shared-task development & 19,998 & 13,332 & 6,666\\
\bottomrule
\end{tabular}
\caption{Claims by collection and evidence status. Fit and check partition the training set. The verdict analysis also includes the 6,666 NEI claims in the development set.}
\label{tab:counts}
\end{table}

We analyzed the training data retrospectively, once both rankings were available. To examine how partial processing affects the comparison, we also report results for the first 11,586 claims in a label-blind ordering of claim IDs. This subset, called the \emph{prefix}, includes 8,766 eligible claims.

We then fixed the fusion rule at equal weights, a rank constant of 60, and an output of five windows. The public development release combines the original FEVER development and test sets. We ranked all 19,998 queries and broke ties at the cutoff before matching the rankings to the released annotations. We subsequently measured page and sentence recall on the saved rankings, reranked the fused candidates, and evaluated verdicts (Appendices~\ref{sec:official}--\ref{sec:verdict}).

\subsection{Fixed retrieval configuration}
To isolate the effect of the scoring rule, we use the same corpus and retrieval unit for both systems. We tokenize each sentence in the FEVER Wikipedia corpus in full and split it into nonoverlapping \emph{windows} of at most 254 content tokens, leaving room for two special tokens. Separate occurrences of identical text remain distinct candidates. The resulting index contains 25,249,197 windows.

BM25 uses case-folded Unicode word tokens with $k_1=1.2$ and $b=.75$. We retain stopwords, apply no stemming, and count each query term once. For dense retrieval, we use the frozen all-MiniLM-L6-v2 encoder. We average the 384-dimensional token representations over unmasked positions and apply L2 normalization. For long queries, we first average the unnormalized window vectors, weighting each by its content token count. Both systems search the full index. MiniLM scores every distinct input and assigns the resulting score to each occurrence. Both systems rank windows by decreasing score, breaking ties by increasing window ID.

\subsection{Four evaluation targets on the same ranking}
For claim $i$, let $\mathcal E_i$ be the collection of nonempty annotated evidence sets. Each element of a set is a sentence identified by its exact (page ID, sentence ID) pair. Let $U_i=\bigcup_{E\in\mathcal E_i}E$ and let $\pi$ map sentences to pages. Write $H_{ik}$ for the sentences represented by at least one of the top $k$ windows. Its subset $F_{ik}$ contains those sentences for which the windows cover every token of at least one occurrence. The four measures are
\begin{align}
D_{ik}&=\frac{|\pi(U_i)\cap\pi(H_{ik})|}{|\pi(U_i)|},\label{eq:page}\\
S_{ik}&=\frac{|U_i\cap H_{ik}|}{|U_i|},\\
C_{ik}&=\mathbf 1[\exists E\in\mathcal E_i:E\subseteq H_{ik}],\\
W_{ik}&=\mathbf 1[\exists E\in\mathcal E_i:E\subseteq F_{ik}].
\end{align}
We evaluate each ranking at $k=5$ and $k=50$. Page recall ($D$) and sentence recall ($S$) credit partial coverage of the union of all alternatives. Complete-set recovery ($C$) instead asks whether the ranking reaches every sentence in any one alternative. For instance, retrieving one of two alternative single sentences gives $S=1/2$ and $C=1$. The stricter measure $W$ also requires full token coverage. It can differ from $C$ when a sentence spans several windows, although the two agree on the rankings studied here. None of the four scores uses the predicted verdict.

For each measure $M$, we compute the paired difference $\Delta M_i=M_i^{\rm MiniLM}-M_i^{\rm BM25}$ on each eligible claim. We average these differences over claims, then examine how the result changes when we give each eligible component equal weight or omit one component at a time. To explain why two measures can favor different systems, we decompose the change in the mean difference into two terms.
\begin{equation}
\overline{\Delta C}-\overline{\Delta D}
=(\overline{\Delta S}-\overline{\Delta D})
+(\overline{\Delta C}-\overline{\Delta S}).
\label{eq:decomposition}
\end{equation}
The first term captures the shift from pages to sentences. The second captures the shift from partial credit across all sentences to completion of any one evidence set.

\subsection{Fusion, reranking, and candidate ceilings}
Let $L_B$ and $L_M$ denote the top 50 windows returned by BM25 and MiniLM, respectively. For each window $w$ in their union, equal-weight RRF with rank constant 60 assigns the score
\begin{equation}
f(w)=\sum_{a\in\{B,M\}\,:\,w\in L_a}
\frac{1}{60+r_a(w)},
\label{eq:rrf}
\end{equation}
where $r_a(w)$ is the rank of $w$ in list $a$, starting at one \citep{cormack2009rrf}. We compare scores as exact fractions, break ties by increasing window ID, and return the first five distinct windows. Fixing the number of windows allows their lengths and retrieval costs to vary.

On the development set, we also use the first 50 windows in the fused ranking as input to a frozen MS MARCO MiniLM cross-encoder. It scores each claim paired with the text of one window, without the page title. We return the five windows with the highest logits, again breaking ties by increasing window ID (Appendix~\ref{sec:reranker}).

To isolate the effect of candidate selection, we ask whether an evaluator who knows the annotations could choose at most five windows that complete an evidence set. The number of claims for which such a choice exists is the \emph{ceiling} for that pool. We evaluate the union of the two top-50 lists (at most 100 windows) on both collections. On the training set, we also examine the full index and the intersection of the lists. On the development set, we compare the union with the 50 windows retained for reranking. Each comparison keeps the output budget and evidence requirements fixed.

\subsection{Checking the rankings and evaluating verdicts}
A second implementation reproduced the training metrics from the saved rankings. We also reconstructed the source graph and processing order. On the development set, we separately tested whether better evidence recovery translated into more correct verdicts. A fixed natural language inference (NLI) model scored each claim against one window at a time. We compared the verdict from the first window with the verdict selected from the first five (Appendix~\ref{sec:verdict}).

\section{Results}
\label{sec:results}

\subsection{How source composition changes the comparison}
With five windows per claim, MiniLM recovers a complete evidence set for 35,894 of the 109,810 eligible training claims, compared with 33,416 for BM25. The advantage is 2.26 percentage points for complete-set recovery, 7.11 points for page recall, and 1.37 points for sentence recall. MiniLM also leads on all three measures across the full development set (Table~\ref{tab:target-source}). How much of this advantage comes from claims linked to the same sources?

\begin{table}[t]
\centering\small
\begin{tabular}{lrrrr}
\toprule
Collection and weighting & Claims & $\Delta D$ & $\Delta S$ & $\Delta C$\\
\midrule
All training, claim weights & 109,810 & +7.11 & +1.37 & +2.26\\
Training, largest component omitted & 25,995 & +3.91 & -1.84 & -1.18\\
All training, equal component weights & 109,810 & +3.15 & -2.82 & -2.29\\
Inherited check, claim weights & 4,806 & +5.13 & -3.04 & -2.16\\
Public development, claim weights & 13,332 & +5.96 & +0.71 & +1.19\\
\bottomrule
\end{tabular}
\caption{Mean differences at five windows (MiniLM minus BM25, in percentage points). Equal weighting treats all 777 eligible training components alike and retains all 109,810 claims. Omitting the largest component leaves 25,995 claims. In every row, $\Delta W=\Delta C$. See Tables~\ref{tab:appendix-3}, \ref{tab:appendix-14}, and~\ref{tab:dev-units}.}
\label{tab:target-source}
\end{table}

Of the 34,028 training components, 777 contain eligible claims. The largest accounts for 83,815 of those claims (76.3\%). Across the other components, BM25 leads by 306 recoveries (3,029 versus 2,723). The largest component must therefore account for a net gain of $2,478+306=2,784$ for MiniLM (Tables~\ref{tab:availability-giant} and~\ref{tab:availability-without}).

\paragraph{At what weight do the systems tie?}
Let $p$ be the weight assigned to the largest component. Give claims equal weight within that component and, separately, within the remainder. At five windows the difference in recovery rates is
\begin{equation}
 \Delta C(p) = p\,\frac{2784}{83815} - (1-p)\,\frac{306}{25995}.
 \label{eq:weight}
\end{equation}
The systems tie at $p\approx0.26166$. The observed share of 0.7633 is well above this threshold, so MiniLM leads. Giving all 777 components equal weight also shifts the weights \emph{within} the remainder, giving BM25 a lead of 2.29 points. At 50 windows, MiniLM leads by 4.11 points with equal claim weights, 1.07 points without the largest component, and 0.12 points with equal component weights.

\paragraph{Does the pattern extend to public development data?}
We group development claims by whether they share an annotated page with training. At five windows, MiniLM gains 172 recoveries among the 4,499 claims with a shared page and loses 13 among the other 8,833, for a net gain of 159. In the latter group, MiniLM leads by 4.06 points in page recall yet trails by 0.15 points in set recovery. At 50 windows, it gains 56 recoveries in that group and 195 in the shared-page group (Tables~\ref{tab:dev-recovery} and~\ref{tab:dev-units}). Here too the reversal occurs at the shorter cutoff. Page overlap measures shared annotations across FEVER releases, irrespective of the encoder's pretraining data.

\subsection{Why page recall and set recovery disagree in the check subset}
An aggregate reversal could arise if MiniLM reached more pages but missed a crucial sentence on the same claims. The check subset lets us test that explanation. At five windows, MiniLM leads by 5.13 points in page recall and trails by 2.16 points in complete-set recovery. Yet on none of the 4,806 claims does MiniLM improve page recall while losing a complete set. Different claims drive the two differences. Both systems succeed on 1,388 claims, BM25 alone on 625, MiniLM alone on 521, and neither on 2,272.

Where, then, does the reversal occur? In Equation~\ref{eq:decomposition}, the move from page to sentence recall reduces MiniLM's relative score by $0.081669$. Moving from sentence recall to complete-set recovery offsets only $0.008745$ of that drop, leaving a total change of $-0.072924$. The first step alone therefore reverses the ordering.

The claim counts explain why. For 3,739 claims, all annotations refer to a single distinct sentence, so $S=C$. MiniLM succeeds on 1,629 of these claims and BM25 on 1,785, a deficit of 156. On the other 1,067 claims MiniLM gains 52 successes (280 versus 228), leaving a net deficit of 104.

Could missing source material or the five-window limit explain the deficit? Across training, 922 claims have no complete evidence set in the index and another 160 require more than five windows. This leaves 108,728 claims for which recovery is possible. In the check subset, the corresponding exclusions are 51 and three. Both systems fail on all 54, so excluding them changes only the denominator, from $-104/4,806$ to $-104/4,752$ (Appendix~\ref{sec:availability}).

The result also survives removal of any one of the 144 eligible check components. Across these omissions, the difference in recovery rates ranges from $-0.028903$ to $-0.017625$.

\subsection{When fusion excludes candidates retrieved by one system}
The 625 claims recovered only by BM25 and the 521 recovered only by MiniLM suggest a benefit from combining the lists. Indeed, RRF improves on both systems in the check subset, across training, and on the development set (Table~\ref{tab:fusion-main}). In training, it recovers evidence for 2,561 claims that both original top-five lists miss. The corresponding counts are 128 in the check subset and 358 on the development set.

The net training gain of 5,940 over BM25 masks two changes. RRF gains 9,418 successes but loses 3,478. How many of these losses could a modest shift in the weights reverse?

\begin{table}[t]
\centering\small
\begin{tabular}{lrrrrrrr}
\toprule
Target & Eligible & BM25 & MiniLM & RRF & Gain B & Loss B & Net B\\
\midrule
All training & 109,810 & 33,416 & 35,894 & 39,356 & 9,418 & 3,478 & +5,940\\
Inherited check & 4,806 & 2,013 & 1,909 & 2,268 & 473 & 218 & +255\\
Public development & 13,332 & 4,879 & 5,038 & 5,705 & 1,281 & 455 & +826\\
\bottomrule
\end{tabular}
\caption{Claims with a complete evidence set in the top five windows. Gain B and Loss B count claims that change from failure to success and from success to failure, respectively, when RRF replaces BM25. Net B is their difference. Each input list contains 50 windows. The check subset is part of training.}
\label{tab:fusion-main}
\end{table}

The answer depends on a property of the scoring rule. A window ranked last in both lists still outscores a window ranked first in just one. By Equation~\ref{eq:rrf}, for any shared window $s\in L_B\cap L_M$ and any window $u$ that appears in only one list,
\begin{equation}
f(s)\geq\frac{2}{110}>\frac{1}{61}\geq f(u).
\label{eq:intersection}
\end{equation}
Thus, whenever the two lists share at least five windows, all five output windows come from the intersection. More generally, with two equally weighted lists of depth $L$ and a nonnegative rank constant $c$, this strict separation holds whenever $2/(c+L)>1/(c+1)$, or $L<c+2$. At equality, a window ranked last in both lists can tie one ranked first in a single list. For $c=60$, depths up to 61 guarantee strict separation.

\paragraph{How far can we change the weights?}
Assign weight $a$ to BM25 and $1-a$ to MiniLM, where $0\leq a\leq1$. A shared window scores at least $1/(c+L)$, whereas a window in just one list scores at most $\max(a,1-a)/(c+1)$. Comparing these bounds shows that every shared window strictly outranks every single-list window for all pairs of lists of depth $L\geq2$ if and only if
\begin{equation}
 \frac{L-1}{c+L}<a<\frac{c+1}{c+L}.
 \label{eq:weights}
\end{equation}
To see why the bounds are sharp, place one window last in both lists. Place another first in the list with the greater weight (either list if the weights are equal) and omit it from the other. The two windows attain the respective bounds. At either endpoint of a nonempty interval they tie, so neither endpoint can be included.

For $L=50$ and $c=60$, the interval is $(49/110,61/110)$. It covers equal weights and a 55:45 split in either direction. To see what this implies for retrieval, consider the 82,001 training claims with at least five shared windows (Table~\ref{tab:intersection-main}). Equal-weight RRF loses 2,775 BM25 successes in this group. For 1,972 of them, no five shared windows complete an annotated set. These failures account for 56.7\% of all 3,478 losses and persist throughout the interval.

For the other 803 losses in this group, some choice of five shared windows would suffice. The existence of such a choice for each claim leaves open whether a single weight could recover them all.

\begin{table}[t]
\centering\small
\begin{tabular}{lrrr}
\toprule
Training subset & Shared $\geq5$ & BM25 successes lost & No feasible shared set\\
\midrule
All training & 82,001 & 2,775 & 1,972\\
Inherited check & 3,412 & 171 & 117\\
\bottomrule
\end{tabular}
\caption{Losses under equal-weight RRF. For claims with at least five shared windows, the last column counts losses that persist even if the evaluator can choose any five shared windows. Table~\ref{tab:fusion-shared} also covers claims with fewer shared windows.}
\label{tab:intersection-main}
\end{table}

Could the overall benefit of fusion depend on how ties are broken? Even if we resolve each fifth-place tie in the least favorable way for RRF, it still beats BM25. Across all tie resolutions, RRF succeeds on 39,097--39,603 training claims and 5,662--5,740 development claims, compared with 33,416 and 4,879 for BM25. In the check subset, the RRF advantage also survives equal weighting of components ($+0.048740$) and every single-component omission (Tables~\ref{tab:fusion-ties}, \ref{tab:fusion-components}, and~\ref{tab:dev-ties}).

\subsection{Which failures can reranking repair?}
A cross-encoder can promote a window that fusion ranks below fifth, provided it survives the cut at 50. On the development set, reranking gains 2,331 successes and loses 112 relative to RRF. This raises the total from 5,705 to 7,924, a net gain of 2,219, or 16.64 percentage points. To determine how much further reranking could help, we compare this total with the ceilings before and after truncation (Table~\ref{tab:reranker-main}).

\begin{table}[t]
\centering\small
\begin{tabular}{lrrrrr}
\toprule
Shortest alternative & Eligible & RRF & Reranker & RRF-50 ceiling & Union ceiling\\
\midrule
All & 13,332 & 5,705 & 7,924 & 8,642 & 9,189\\
One sentence & 12,128 & 5,664 & 7,841 & 8,472 & 8,990\\
Two or more & 1,204 & 41 & 83 & 170 & 199\\
\bottomrule
\end{tabular}
\caption{Development claims for which five windows suffice. RRF and Reranker report observed successes. The two ceilings give the best possible counts when choosing up to five windows from the 50 retained by RRF or from the union of both top-50 lists. The results agree for $C$ and $W$.}
\label{tab:reranker-main}
\end{table}

\begin{figure}[tb]
\centering\includegraphics[width=.97\linewidth]{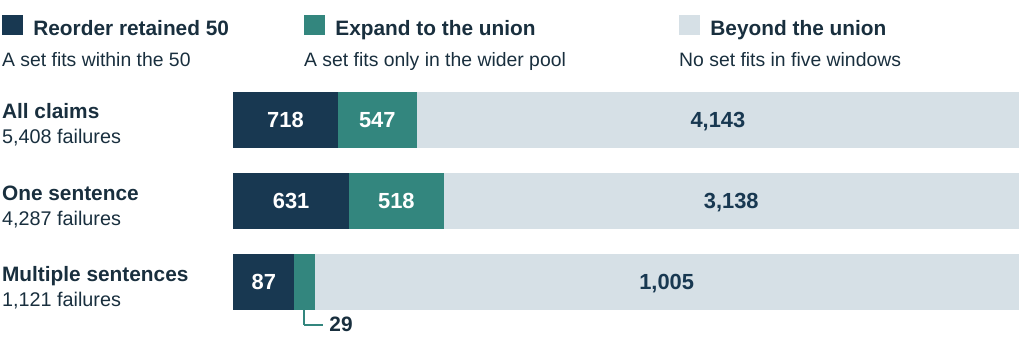}
\caption{Where the reranker missed complete evidence on the development set. Each bar divides the failures into the three categories in Equation~\ref{eq:loss}. Numbers are claim counts. The last two rows group claims by the size of the smallest annotated evidence set.}
\label{fig:losses}
\end{figure}

For each eligible claim, let $Y$ indicate whether the reranker's top five windows complete an evidence set. Let $H$ indicate whether the retained 50 contain five windows that suffice, and $U$ whether a successful choice of five exists in the union. The top five lie within the retained 50, which in turn lie within the union, so $Y\leq H\leq U$. It follows that
\begin{equation}
 1-Y=(H-Y)+(U-H)+(1-U).
 \label{eq:loss}
\end{equation}
For each failure, exactly one term on the right equals one. The first counts failures that a different ordering of the retained candidates could correct. The second counts claims for which truncation removed the last feasible evidence set. The third counts claims for which even the full union falls short at five windows. Summing over claims gives $5,408=718+547+4,143$ (Figure~\ref{fig:losses}). Thus, reordering alone can resolve at most 13.3\% of the failures. The other 86.7\% require changing the candidate pool or the output budget.

Claims that require several sentences pose difficulties at two stages. First, the retained pool contains a feasible set for only 170 of 1,204 such claims (14.1\%), compared with 8,472 of 12,128 claims for which one sentence suffices (69.9\%). Second, even when a set is feasible, the reranker recovers it less often for claims requiring several sentences (83 of 170, or 48.8\%) than for those requiring just one (7,841 of 8,472, or 92.6\%).

Of the 1,121 failures in the multi-sentence group, reranking alone could therefore resolve at most 87 (7.8\%). Restoring access to the full union would make another 29 feasible. For the remaining 1,005, five windows from that union cannot suffice.

The reranking gain varies little with source weights. It is 15.90 points with equal component weights, 16.65 without the largest component, and 16.49--16.69 across all single-component omissions (Appendix~\ref{sec:reranker}).

\subsection{How evidence recovery relates to verdict accuracy}
Does better retrieval yield more correct verdicts? We separate two decisions using a fixed NLI model (Appendix~\ref{sec:verdict}).

First, we keep the five-window decision rule fixed and replace RRF with the reranked list. Correct verdicts rise from 10,782 to 11,194. This gain of 412 spans all 19,998 claims, including NEI. The 2,219 additional evidence recoveries concern only the 13,332 eligible claims.

Second, we keep the reranked list fixed. Choosing the strongest non-neutral margin among five windows instead of using the first window reduces correct verdicts from 12,419 to 11,194 (Table~\ref{tab:verdict}). A later window can displace a correct neutral verdict. The rule yields 1,239 more correct REFUTES verdicts but 581 fewer correct SUPPORTS verdicts and 1,883 fewer correct NEI verdicts.

\FloatBarrier

\section{Discussion and conclusion}
In the opening example, the system with higher page recall missed a crucial sentence on the same claim. The check subset shows why that example alone cannot explain a reversal in aggregate scores. Every claim on which MiniLM improves page recall lies outside the group on which it loses a complete set. Paired outcomes reveal where the losses occur.

At five windows, the largest training component accounts for more than MiniLM's entire net gain. Equation~\ref{eq:weight} gives the weight at which the systems tie. At 50 windows, MiniLM leads in the largest component and elsewhere, so the reversal depends on the output budget.

For fusion, changing the weights to 55:45 in either direction leaves 1,972 losses intact (Equation~\ref{eq:weights}). A useful test would admit windows unique to one list and count how many of these losses it reverses and how many of the 9,418 gains it preserves.

Even an ideal ranker choosing five windows from the full union would miss 4,143 claims. The multi-sentence results suggest two experiments. Expanding the search could help the 1,005 cases beyond the union ceiling. Joint sentence selection could improve recovery in the 170 cases where the retained pool already suffices.

\paragraph{Scope and implications.}
We evaluated one BM25 configuration and one frozen encoder on FEVER. A popular page can link unrelated events, while related claims may share neither pages nor wording. Additional valid evidence beyond the annotations could raise the ceilings.

We recommend reporting paired gains and losses by source group alongside the three counts in Equation~\ref{eq:loss}. The first points to ranking, the second to candidate retention, and the third to the initial search, the annotations, or the output budget.

\section*{Data and code availability}
The \href{https://fever.ai/dataset/fever.html}{FEVER dataset page} provides the claims, annotations, and Wikipedia snapshot. Appendix~\ref{sec:checks} gives Python code to verify the main calculations. Reproducing individual scores requires a fresh search or the original rankings and source mappings. The per-claim records and retrieval programs are not included.

\section*{Ethical considerations}
We used public benchmark data and collected no new human judgments. We report aggregate results without reproducing individual claims or Wikipedia passages.

\acks{This work was supported by the Ministry of Education, Culture, Sports, Science and Technology (MEXT), Japan, through the Supporting Pioneering Research through AI for 1,000 Discovery challenges (SPReAD) program (grant number JPMXP1726267148 awarded to TT; \url{https://www.mext.go.jp/aifors_spread/}). The funder had no role in study design, data collection and analysis, decision to publish, or preparation of the manuscript.}

\paragraph{Competing interests.} The author declares no competing interests.

\paragraph{Use of generative AI.}
OpenAI Codex assisted with study design, literature and source searches, coding, analysis, figures and drafting. ChatGPT helped revise the manuscript, check references and aggregate calculations, and prepare submission materials. The author takes full responsibility.

\clearpage
\appendix
\section{Training claims and scoring checks}

FEVER pairs claims written for a fact verification task with evidence from English Wikipedia. We score each claim with evidence at both cutoffs using all four measures.

Of the 145,449 training claims, 109,810 have evidence and 35,639 carry the NEI label. The first 11,586 claims in processing order include 8,766 eligible claims. The remaining 133,863 include 101,044 eligible claims.

An independent implementation using exact fractions reproduced all 72 aggregate values for the full training set and all 72 for the prefix. For each eligible claim, $C$ and $W$ agreed at both cutoffs. Appendix~\ref{sec:availability} examines whether the original corpus and the indexes contain the annotated evidence.

\section{Processing order and source partitions}
The original training file contains 33,024,303 bytes and has the following SHA-256 digest:
\begin{quote}\path{eba7e8f87076753f8494718b9a857827af7bf73e76c9e4b75420207d26e588b6}.\end{quote}
The labels comprise 80,035 SUPPORTS, 29,775 REFUTES, and 35,639 NEI cases. To order the claims, we hashed a fixed ASCII string followed by a line feed and the decimal claim ID, with no trailing newline. The fixed string has the following hexadecimal representation:
\begin{quote}\texttt{5350524541445f4645565f46554c4c544558545f}\par
\texttt{51554552595f4f524445525f5631}.\end{quote}
Concatenate the two lines before decoding. We sorted by SHA-256 digest, breaking ties by numeric claim ID. This order determines which claims enter the prefix.

We built the graph described in Section~\ref{sec:methods} before filtering claims for eligibility. It has 34,028 components, including those containing only NEI claims. The fit/check assignment uses a separate hash of the sorted IDs in each component. Reproducing that split exactly requires the original mapping or hashing routine. The component counts and the analysis of the largest component depend only on the graph.

The first 11 batches comprised 11,586 claims. We processed the rest in the same order and inspected the full results before choosing to examine the check subset at five windows, decompose the differences, and vary the grouping and weights. Comparing the prefix with the remainder shows how the mix of claims changes as processing proceeds.

\section{Denominators and composition}

\begin{table*}[htbp]
\centering\small
\begin{tabular}{llrrrrr}
\toprule
Scope & Group & Reported & Eligible & NEI & SUP & REF\\\midrule
full & all & 145449 & 109810 & 35639 & 80035 & 29775\\
full & fit & 133651 & 105004 & 28647 & 76541 & 28463\\
full & check & 11798 & 4806 & 6992 & 3494 & 1312\\
prefix & all & 11586 & 8766 & 2820 & 6424 & 2342\\
prefix & fit & 10635 & 8379 & 2256 & 6152 & 2227\\
prefix & check & 951 & 387 & 564 & 272 & 115\\
remainder & all & 133863 & 101044 & 32819 & 73611 & 27433\\
remainder & fit & 123016 & 96625 & 26391 & 70389 & 26236\\
remainder & check & 10847 & 4419 & 6428 & 3222 & 1197\\
\bottomrule\end{tabular}
\caption{Claim counts by processing stage and training subset. Eligible claims comprise SUPPORTS (SUP) and REFUTES (REF) cases. Adding NEI gives the total in the Reported column.}
\label{tab:appendix-1}
\end{table*}

\begin{table*}[htbp]
\centering\small
\begin{tabular}{llrrrr}
\toprule
Scope & Group & One sentence & Min. set $>1$ & Components & Largest\\\midrule
full & all & 76770 & 12958 & 777 & 83815\\
full & fit & 73031 & 12614 & 633 & 83815\\
full & check & 3739 & 344 & 144 & 184\\
prefix & all & 6100 & 1062 & 697 & 6701\\
prefix & fit & 5808 & 1034 & 565 & 6701\\
prefix & check & 292 & 28 & 132 & 9\\
remainder & all & 70670 & 11896 & 777 & 77114\\
remainder & fit & 67223 & 11580 & 633 & 77114\\
remainder & check & 3447 & 316 & 144 & 175\\
\bottomrule\end{tabular}
\caption{Composition of the training subsets. One sentence counts claims with just one distinct annotated sentence across all alternatives. Min. set $>1$ counts claims for which every alternative requires several sentences. Largest gives the number of eligible claims in the largest component within the row.}
\label{tab:appendix-2}
\end{table*}

No claim appears in both the prefix and the remainder. They nevertheless share all 697 eligible components represented in the prefix, including all 132 eligible check components. Of the 777 eligible components in the full training set, the largest contains 84,548 claims, including 83,815 eligible claims. All belong to fit.

\FloatBarrier
\section{Retrieval settings and evidence matching}
The index covers 5,416,537 Wikipedia records, 25,247,890 valid sentence rows, and 25,249,197 windows, with a total of 463,680,474 lexical tokens. To avoid encoding identical inputs repeatedly, we cache vectors for the 23,730,328 distinct token sequences. We then assign scores to the original windows, so repeated occurrences can occupy separate ranks. Appendix~\ref{sec:availability} checks how many annotated sentences occur in this collection.

The all-MiniLM-L6-v2 weights file has the following hash:
\begin{quote}\path{53aa51172d142c89d9012cce15ae4d6cc0ca6895895114379cacb4fab128d9db}.\end{quote}
We ran the encoder in evaluation mode with eager attention and FP32 arithmetic, disabling gradients, mixed precision, and TF32. We averaged the unmasked token vectors, including CLS and SEP, and applied L2 normalization once to the 384-dimensional result. For queries spanning multiple windows, we first averaged the window vectors in proportion to their content token counts. We encoded 128 inputs per batch and exhaustively scored blocks of 256 queries against 4,096 inputs at a time.

For BM25, we case-folded the query and extracted distinct Unicode words matching \verb|(?u)\b\w+\b|. We kept stopwords and applied no stemming. Let $t$ denote the frequency of a query term in a window of length $l$, $\bar l$ the mean window length, $N$ the number of windows, and $df$ the number containing the term. Each distinct query term contributes
\[
\begin{aligned}&\log\left(1+\frac{N-df+0.5}{df+0.5}\right)\\&\quad{}\times\frac{t(1.2+1)}{t+1.2(1-0.75+0.75l/\bar l)}.\end{aligned}
\]
We summed these contributions in double precision. Both systems use the sentence text without a page title and rank windows by decreasing score, breaking ties by increasing window ID.

For evidence matching, we use the exact Unicode page ID and the original nonnegative integer sentence ID. We preserve case and page titles and use the sentence ID even when it differs from the row number. Each window maps to a source occurrence, its page and sentence IDs, a token interval, and a hash of the source text. For $W$, all tokens of each required sentence must come from a single occurrence of that sentence. Coverage refers to token positions, so it need not extend to every source character. We remove repeated sentence references within each set. Every eligible claim retains at least one nonempty set.

Because $D$ and $S$ use the union of the annotations, either can fall below $C$ or $W$ when the system retrieves one complete alternative but misses others.

The formula above specifies the BM25 variant used here \citep{robertson2009}. For dense retrieval, we used the same frozen Sentence Transformers checkpoint for queries and evidence windows \citep{sentence-transformers-minilm}.

\section{Mean scores at both cutoffs}Tables~\ref{tab:appendix-3}--\ref{tab:appendix-5} report the four mean scores for each retriever and training subset. Tables~\ref{tab:appendix-1} and~\ref{tab:appendix-2} give the corresponding sample sizes.

\begin{table*}[htbp]
\centering\small
\begin{tabular}{llrrrrr}
\toprule
Group & Arm & $k$ & $D$ & $S$ & $C$ & $W$\\\midrule
all & bm25 & 5 & 0.356814 & 0.298705 & 0.304307 & 0.304307\\
all & minilm & 5 & 0.427945 & 0.312426 & 0.326874 & 0.326874\\
all & delta & 5 & 0.071131 & 0.013720 & 0.022566 & 0.022566\\
all & bm25 & 50 & 0.639180 & 0.484869 & 0.505482 & 0.505482\\
all & minilm & 50 & 0.728350 & 0.511866 & 0.546535 & 0.546535\\
all & delta & 50 & 0.089170 & 0.026997 & 0.041053 & 0.041053\\
fit & bm25 & 5 & 0.351652 & 0.293748 & 0.299065 & 0.299065\\
fit & minilm & 5 & 0.423691 & 0.309487 & 0.323654 & 0.323654\\
fit & delta & 5 & 0.072039 & 0.015739 & 0.024590 & 0.024590\\
fit & bm25 & 50 & 0.634411 & 0.479289 & 0.499657 & 0.499657\\
fit & minilm & 50 & 0.726057 & 0.508514 & 0.543065 & 0.543065\\
fit & delta & 50 & 0.091647 & 0.029224 & 0.043408 & 0.043408\\
check & bm25 & 5 & 0.469589 & 0.407023 & 0.418851 & 0.418851\\
check & minilm & 5 & 0.520873 & 0.376638 & 0.397212 & 0.397212\\
check & delta & 5 & 0.051284 & -0.030384 & -0.021640 & -0.021640\\
check & bm25 & 50 & 0.743380 & 0.606777 & 0.632751 & 0.632751\\
check & minilm & 50 & 0.778434 & 0.585106 & 0.622347 & 0.622347\\
check & delta & 50 & 0.035054 & -0.021671 & -0.010404 & -0.010404\\
\bottomrule\end{tabular}
\caption{Mean scores on the full training set. Each difference is the MiniLM mean minus the BM25 mean at the same cutoff.}
\label{tab:appendix-3}
\end{table*}

\begin{table*}[htbp]
\centering\small
\begin{tabular}{llrrrrr}
\toprule
Group & Arm & $k$ & $D$ & $S$ & $C$ & $W$\\\midrule
all & bm25 & 5 & 0.354367 & 0.295964 & 0.300821 & 0.300821\\
all & minilm & 5 & 0.427412 & 0.310498 & 0.323751 & 0.323751\\
all & delta & 5 & 0.073045 & 0.014534 & 0.022930 & 0.022930\\
all & bm25 & 50 & 0.641010 & 0.482538 & 0.506160 & 0.506160\\
all & minilm & 50 & 0.729624 & 0.510159 & 0.545289 & 0.545289\\
all & delta & 50 & 0.088613 & 0.027620 & 0.039128 & 0.039128\\
fit & bm25 & 5 & 0.349073 & 0.291769 & 0.295859 & 0.295859\\
fit & minilm & 5 & 0.424447 & 0.309171 & 0.322115 & 0.322115\\
fit & delta & 5 & 0.075374 & 0.017403 & 0.026256 & 0.026256\\
fit & bm25 & 50 & 0.636364 & 0.478086 & 0.501134 & 0.501134\\
fit & minilm & 50 & 0.727414 & 0.507930 & 0.542427 & 0.542427\\
fit & delta & 50 & 0.091050 & 0.029845 & 0.041294 & 0.041294\\
check & bm25 & 5 & 0.468992 & 0.386803 & 0.408269 & 0.408269\\
check & minilm & 5 & 0.491602 & 0.339231 & 0.359173 & 0.359173\\
check & delta & 5 & 0.022610 & -0.047573 & -0.049096 & -0.049096\\
check & bm25 & 50 & 0.741602 & 0.578950 & 0.614987 & 0.614987\\
check & minilm & 50 & 0.777455 & 0.558410 & 0.607235 & 0.607235\\
check & delta & 50 & 0.035853 & -0.020540 & -0.007752 & -0.007752\\
\bottomrule\end{tabular}
\caption{Mean scores on the first 11,586 training claims in processing order, restricted to eligible claims. Differences are MiniLM minus BM25.}
\label{tab:appendix-4}
\end{table*}

\begin{table*}[htbp]
\centering\small
\begin{tabular}{llrrrrr}
\toprule
Group & Arm & $k$ & $D$ & $S$ & $C$ & $W$\\\midrule
all & bm25 & 5 & 0.357026 & 0.298943 & 0.304610 & 0.304610\\
all & minilm & 5 & 0.427991 & 0.312593 & 0.327145 & 0.327145\\
all & delta & 5 & 0.070965 & 0.013650 & 0.022535 & 0.022535\\
all & bm25 & 50 & 0.639021 & 0.485071 & 0.505423 & 0.505423\\
all & minilm & 50 & 0.728239 & 0.512014 & 0.546643 & 0.546643\\
all & delta & 50 & 0.089218 & 0.026943 & 0.041220 & 0.041220\\
fit & bm25 & 5 & 0.351876 & 0.293919 & 0.299343 & 0.299343\\
fit & minilm & 5 & 0.423626 & 0.309514 & 0.323788 & 0.323788\\
fit & delta & 5 & 0.071750 & 0.015595 & 0.024445 & 0.024445\\
fit & bm25 & 50 & 0.634241 & 0.479394 & 0.499529 & 0.499529\\
fit & minilm & 50 & 0.725940 & 0.508564 & 0.543120 & 0.543120\\
fit & delta & 50 & 0.091698 & 0.029171 & 0.043591 & 0.043591\\
check & bm25 & 5 & 0.469641 & 0.408793 & 0.419778 & 0.419778\\
check & minilm & 5 & 0.523437 & 0.379914 & 0.400543 & 0.400543\\
check & delta & 5 & 0.053796 & -0.028879 & -0.019235 & -0.019235\\
check & bm25 & 50 & 0.743535 & 0.609214 & 0.634306 & 0.634306\\
check & minilm & 50 & 0.778520 & 0.587444 & 0.623671 & 0.623671\\
check & delta & 50 & 0.034984 & -0.021770 & -0.010636 & -0.010636\\
\bottomrule\end{tabular}
\caption{Mean scores for eligible training claims after the prefix. Differences are MiniLM minus BM25.}
\label{tab:appendix-5}
\end{table*}

\section{Paired results and algebraic contrasts}
\begin{figure*}[htbp]\centering\includegraphics[width=\textwidth]{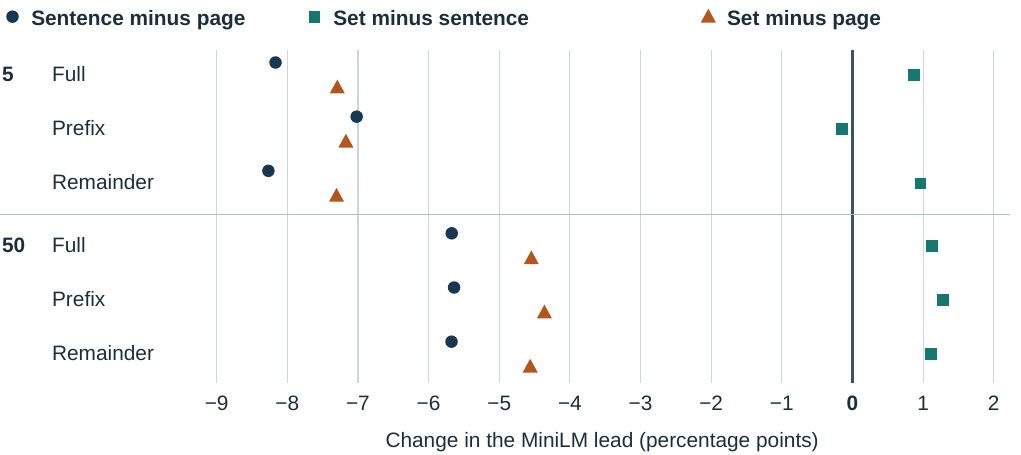}\caption{Changes in the check subset at both cutoffs. In each row, the values marked by the circle and square sum to the value marked by the triangle. The prefix and remainder share source components.}\label{fig:scope}\end{figure*}

We subtract the BM25 score from the MiniLM score for each claim before rounding. Table~\ref{tab:appendix-6} reports how often each system scores higher. Table~\ref{tab:appendix-7} and Figure~\ref{fig:scope} show how the mean difference changes as we move from page recall to sentence recall and then to set recovery.

\begin{table*}[htbp]
\centering\small
\begin{tabular}{lrllllr}
\toprule
Group & $k$ & Metric & MiniLM wins & Ties & BM25 wins & $\Delta$\\\midrule
all & 5 & D & 20407 & 78039 & 11364 & 0.071131\\
all & 5 & S & 14732 & 83405 & 11673 & 0.013720\\
all & 5 & C & 12424 & 87440 & 9946 & 0.022566\\
all & 5 & W & 12424 & 87440 & 9946 & 0.022566\\
all & 50 & D & 21934 & 76804 & 11072 & 0.089170\\
all & 50 & S & 18630 & 78110 & 13070 & 0.026997\\
all & 50 & C & 14853 & 84612 & 10345 & 0.041053\\
all & 50 & W & 14853 & 84612 & 10345 & 0.041053\\
fit & 5 & D & 19523 & 74736 & 10745 & 0.072039\\
fit & 5 & S & 14164 & 79857 & 10983 & 0.015739\\
fit & 5 & C & 11903 & 83780 & 9321 & 0.024590\\
fit & 5 & W & 11903 & 83780 & 9321 & 0.024590\\
fit & 50 & D & 21267 & 73148 & 10589 & 0.091647\\
fit & 50 & S & 18032 & 74547 & 12425 & 0.029224\\
fit & 50 & C & 14338 & 80886 & 9780 & 0.043408\\
fit & 50 & W & 14338 & 80886 & 9780 & 0.043408\\
check & 5 & D & 884 & 3303 & 619 & 0.051284\\
check & 5 & S & 568 & 3548 & 690 & -0.030384\\
check & 5 & C & 521 & 3660 & 625 & -0.021640\\
check & 5 & W & 521 & 3660 & 625 & -0.021640\\
check & 50 & D & 667 & 3656 & 483 & 0.035054\\
check & 50 & S & 598 & 3563 & 645 & -0.021671\\
check & 50 & C & 515 & 3726 & 565 & -0.010404\\
check & 50 & W & 515 & 3726 & 565 & -0.010404\\
\bottomrule\end{tabular}
\caption{Paired comparisons across training claims. A tie means equal scores, including equal partial recall. For $C$ and $W$, ties are joint successes or joint failures.}
\label{tab:appendix-6}
\end{table*}

\begin{table*}[htbp]
\centering\small
\begin{tabular}{lrrrr}
\toprule
Scope & $k$ & $\Delta S-\Delta D$ & $\Delta C-\Delta S$ & $\Delta C-\Delta D$\\\midrule
full & 5 & -0.081669 & 0.008745 & -0.072924\\
full & 50 & -0.056726 & 0.011268 & -0.045458\\
prefix & 5 & -0.070183 & -0.001523 & -0.071705\\
prefix & 50 & -0.056393 & 0.012788 & -0.043605\\
remainder & 5 & -0.082675 & 0.009644 & -0.073031\\
remainder & 50 & -0.056755 & 0.011135 & -0.045620\\
\bottomrule\end{tabular}
\caption{Changes in the mean MiniLM advantage in the check subset. The first two contrasts sum to the third before rounding, as in Equation~\ref{eq:decomposition}.}
\label{tab:appendix-7}
\end{table*}

At five windows, both systems recover a complete set for 1,388 check claims, only BM25 for 625, only MiniLM for 521, and neither for 2,272. At 50 windows, the corresponding counts are 2,476, 565, 515, and 1,250. The counts agree for $C$ and $W$. At five windows, none of the 625 claims recovered only by BM25 has higher page recall under MiniLM.

\section{Results by annotation characteristics}

Tables~\ref{tab:appendix-8}--\ref{tab:appendix-13} group claims by verdict, annotation characteristics, and source component. The groups overlap across these classifications. The subscripts B and M denote BM25 and MiniLM. Each difference compares MiniLM with BM25 on the same claims. Document and sentence counts refer to the union of all alternatives. Minimum set size counts sentences in the shortest alternative, which may differ from the number of reasoning steps.

\begin{table*}[htbp]
\centering\small
\begin{tabular}{lrrrrrrr}
\toprule
Stratum & $n$ & $C_B$ & $C_M$ & $\Delta D$ & $\Delta S$ & $\Delta C$ & $\Delta W$\\\midrule
SUPPORTS & 80035 & 0.3270 & 0.3494 & 0.0763 & 0.0125 & 0.0224 & 0.0224\\
REFUTES & 29775 & 0.2433 & 0.2664 & 0.0572 & 0.0171 & 0.0231 & 0.0231\\
1 document & 91441 & 0.3495 & 0.3700 & 0.0739 & 0.0134 & 0.0205 & 0.0205\\
>1 documents & 18369 & 0.0795 & 0.1123 & 0.0576 & 0.0155 & 0.0328 & 0.0328\\
1 sentence & 76770 & 0.3785 & 0.3860 & 0.0640 & 0.0075 & 0.0075 & 0.0075\\
>1 sentences & 33040 & 0.1318 & 0.1894 & 0.0878 & 0.0282 & 0.0576 & 0.0576\\
1 alternative & 88561 & 0.3314 & 0.3382 & 0.0644 & 0.0082 & 0.0068 & 0.0068\\
>1 alternatives & 21249 & 0.1916 & 0.2799 & 0.0992 & 0.0367 & 0.0883 & 0.0883\\
Min. set =1 & 96852 & 0.3420 & 0.3672 & 0.0719 & 0.0138 & 0.0252 & 0.0252\\
Min. set >1 & 12958 & 0.0226 & 0.0253 & 0.0651 & 0.0129 & 0.0027 & 0.0027\\
Largest comp. & 83815 & 0.2759 & 0.3091 & 0.0811 & 0.0237 & 0.0332 & 0.0332\\
Other comp. & 25995 & 0.3960 & 0.3843 & 0.0391 & -0.0184 & -0.0118 & -0.0118\\
\bottomrule\end{tabular}
\caption{All eligible training claims, five windows: recovery rates and paired differences by annotation and source group.}
\label{tab:appendix-8}
\end{table*}

\begin{table*}[htbp]
\centering\small
\begin{tabular}{lrrrrrrr}
\toprule
Stratum & $n$ & $C_B$ & $C_M$ & $\Delta D$ & $\Delta S$ & $\Delta C$ & $\Delta W$\\\midrule
SUPPORTS & 80035 & 0.5294 & 0.5723 & 0.0989 & 0.0279 & 0.0429 & 0.0429\\
REFUTES & 29775 & 0.4413 & 0.4774 & 0.0631 & 0.0244 & 0.0361 & 0.0361\\
1 document & 91441 & 0.5646 & 0.6018 & 0.0944 & 0.0287 & 0.0372 & 0.0372\\
>1 documents & 18369 & 0.2113 & 0.2714 & 0.0631 & 0.0188 & 0.0602 & 0.0602\\
1 sentence & 76770 & 0.5896 & 0.6067 & 0.0816 & 0.0171 & 0.0171 & 0.0171\\
>1 sentences & 33040 & 0.3099 & 0.4066 & 0.1068 & 0.0500 & 0.0967 & 0.0967\\
1 alternative & 88561 & 0.5239 & 0.5401 & 0.0815 & 0.0166 & 0.0162 & 0.0162\\
>1 alternatives & 21249 & 0.4289 & 0.5734 & 0.1213 & 0.0703 & 0.1445 & 0.1445\\
Min. set =1 & 96852 & 0.5610 & 0.6059 & 0.0909 & 0.0288 & 0.0449 & 0.0449\\
Min. set >1 & 12958 & 0.0905 & 0.1027 & 0.0762 & 0.0132 & 0.0122 & 0.0122\\
Largest comp. & 83815 & 0.4778 & 0.5282 & 0.1002 & 0.0350 & 0.0505 & 0.0505\\
Other comp. & 25995 & 0.5949 & 0.6055 & 0.0537 & 0.0011 & 0.0107 & 0.0107\\
\bottomrule\end{tabular}
\caption{All eligible training claims, fifty windows: recovery rates and paired differences by annotation and source group.}
\label{tab:appendix-9}
\end{table*}

\begin{table*}[htbp]
\centering\small
\begin{tabular}{lrrrrrrr}
\toprule
Stratum & $n$ & $C_B$ & $C_M$ & $\Delta D$ & $\Delta S$ & $\Delta C$ & $\Delta W$\\\midrule
SUPPORTS & 76541 & 0.3215 & 0.3458 & 0.0774 & 0.0145 & 0.0244 & 0.0244\\
REFUTES & 28463 & 0.2388 & 0.2640 & 0.0576 & 0.0192 & 0.0252 & 0.0252\\
1 document & 87097 & 0.3444 & 0.3671 & 0.0749 & 0.0156 & 0.0228 & 0.0228\\
>1 documents & 17907 & 0.0786 & 0.1121 & 0.0581 & 0.0163 & 0.0335 & 0.0335\\
1 sentence & 73031 & 0.3735 & 0.3835 & 0.0651 & 0.0100 & 0.0100 & 0.0100\\
>1 sentences & 31973 & 0.1291 & 0.1870 & 0.0878 & 0.0288 & 0.0579 & 0.0579\\
1 alternative & 84497 & 0.3260 & 0.3350 & 0.0655 & 0.0106 & 0.0090 & 0.0090\\
>1 alternatives & 20507 & 0.1881 & 0.2768 & 0.0991 & 0.0370 & 0.0888 & 0.0888\\
Min. set =1 & 92390 & 0.3369 & 0.3644 & 0.0729 & 0.0160 & 0.0275 & 0.0275\\
Min. set >1 & 12614 & 0.0220 & 0.0252 & 0.0655 & 0.0141 & 0.0032 & 0.0032\\
Largest comp. & 83815 & 0.2759 & 0.3091 & 0.0811 & 0.0237 & 0.0332 & 0.0332\\
Other comp. & 21189 & 0.3909 & 0.3813 & 0.0364 & -0.0156 & -0.0095 & -0.0095\\
\bottomrule\end{tabular}
\caption{Fit subset, five windows: recovery rates and paired differences by annotation and source group.}
\label{tab:appendix-10}
\end{table*}

\begin{table*}[htbp]
\centering\small
\begin{tabular}{lrrrrrrr}
\toprule
Stratum & $n$ & $C_B$ & $C_M$ & $\Delta D$ & $\Delta S$ & $\Delta C$ & $\Delta W$\\\midrule
SUPPORTS & 76541 & 0.5235 & 0.5686 & 0.1013 & 0.0301 & 0.0452 & 0.0452\\
REFUTES & 28463 & 0.4357 & 0.4744 & 0.0657 & 0.0269 & 0.0387 & 0.0387\\
1 document & 87097 & 0.5592 & 0.5989 & 0.0974 & 0.0313 & 0.0397 & 0.0397\\
>1 documents & 17907 & 0.2100 & 0.2713 & 0.0638 & 0.0193 & 0.0613 & 0.0613\\
1 sentence & 73031 & 0.5844 & 0.6043 & 0.0850 & 0.0200 & 0.0200 & 0.0200\\
>1 sentences & 31973 & 0.3062 & 0.4031 & 0.1068 & 0.0503 & 0.0969 & 0.0969\\
1 alternative & 84497 & 0.5179 & 0.5367 & 0.0845 & 0.0191 & 0.0188 & 0.0188\\
>1 alternatives & 20507 & 0.4245 & 0.5692 & 0.1210 & 0.0709 & 0.1447 & 0.1447\\
Min. set =1 & 92390 & 0.5557 & 0.6032 & 0.0937 & 0.0314 & 0.0475 & 0.0475\\
Min. set >1 & 12614 & 0.0895 & 0.1026 & 0.0767 & 0.0135 & 0.0131 & 0.0131\\
Largest comp. & 83815 & 0.4778 & 0.5282 & 0.1002 & 0.0350 & 0.0505 & 0.0505\\
Other comp. & 21189 & 0.5863 & 0.6017 & 0.0580 & 0.0063 & 0.0154 & 0.0154\\
\bottomrule\end{tabular}
\caption{Fit subset, fifty windows: recovery rates and paired differences by annotation and source group.}
\label{tab:appendix-11}
\end{table*}

\begin{table*}[htbp]
\centering\small
\begin{tabular}{lrrrrrrr}
\toprule
Stratum & $n$ & $C_B$ & $C_M$ & $\Delta D$ & $\Delta S$ & $\Delta C$ & $\Delta W$\\\midrule
SUPPORTS & 3494 & 0.4485 & 0.4264 & 0.0528 & -0.0312 & -0.0220 & -0.0220\\
REFUTES & 1312 & 0.3399 & 0.3194 & 0.0471 & -0.0281 & -0.0206 & -0.0206\\
1 document & 4344 & 0.4514 & 0.4268 & 0.0527 & -0.0318 & -0.0246 & -0.0246\\
>1 documents & 462 & 0.1126 & 0.1190 & 0.0378 & -0.0171 & 0.0065 & 0.0065\\
1 sentence & 3739 & 0.4774 & 0.4357 & 0.0412 & -0.0417 & -0.0417 & -0.0417\\
>1 sentences & 1067 & 0.2137 & 0.2624 & 0.0867 & 0.0093 & 0.0487 & 0.0487\\
1 alternative & 4064 & 0.4427 & 0.4033 & 0.0420 & -0.0409 & -0.0394 & -0.0394\\
>1 alternatives & 742 & 0.2884 & 0.3639 & 0.1023 & 0.0271 & 0.0755 & 0.0755\\
Min. set =1 & 4462 & 0.4478 & 0.4256 & 0.0515 & -0.0302 & -0.0222 & -0.0222\\
Min. set >1 & 344 & 0.0436 & 0.0291 & 0.0491 & -0.0332 & -0.0145 & -0.0145\\
Largest comp. & 184 & 0.2391 & 0.2174 & 0.0163 & -0.0241 & -0.0217 & -0.0217\\
Other comp. & 4622 & 0.4260 & 0.4044 & 0.0527 & -0.0306 & -0.0216 & -0.0216\\
\bottomrule\end{tabular}
\caption{Check subset, five windows: recovery rates and paired differences by annotation and source group.}
\label{tab:appendix-12}
\end{table*}

\begin{table*}[htbp]
\centering\small
\begin{tabular}{lrrrrrrr}
\toprule
Stratum & $n$ & $C_B$ & $C_M$ & $\Delta D$ & $\Delta S$ & $\Delta C$ & $\Delta W$\\\midrule
SUPPORTS & 3494 & 0.6586 & 0.6523 & 0.0452 & -0.0188 & -0.0063 & -0.0063\\
REFUTES & 1312 & 0.5640 & 0.5427 & 0.0081 & -0.0292 & -0.0213 & -0.0213\\
1 document & 4344 & 0.6724 & 0.6591 & 0.0352 & -0.0238 & -0.0134 & -0.0134\\
>1 documents & 462 & 0.2597 & 0.2771 & 0.0335 & -0.0015 & 0.0173 & 0.0173\\
1 sentence & 3739 & 0.6930 & 0.6539 & 0.0144 & -0.0390 & -0.0390 & -0.0390\\
>1 sentences & 1067 & 0.4217 & 0.5117 & 0.1073 & 0.0392 & 0.0900 & 0.0900\\
1 alternative & 4064 & 0.6481 & 0.6102 & 0.0178 & -0.0358 & -0.0379 & -0.0379\\
>1 alternatives & 742 & 0.5485 & 0.6887 & 0.1297 & 0.0556 & 0.1402 & 0.1402\\
Min. set =1 & 4462 & 0.6717 & 0.6620 & 0.0333 & -0.0233 & -0.0096 & -0.0096\\
Min. set >1 & 344 & 0.1279 & 0.1076 & 0.0574 & -0.0004 & -0.0203 & -0.0203\\
Largest comp. & 184 & 0.4130 & 0.5272 & 0.2333 & 0.0596 & 0.1141 & 0.1141\\
Other comp. & 4622 & 0.6415 & 0.6261 & 0.0272 & -0.0249 & -0.0154 & -0.0154\\
\bottomrule\end{tabular}
\caption{Check subset, fifty windows: recovery rates and paired differences by annotation and source group.}
\label{tab:appendix-13}
\end{table*}

\FloatBarrier
\section{Sensitivity to source weights}
Table~\ref{tab:appendix-14} compares equal weights for claims with equal weights for components. To assess the influence of individual components, we also omit each eligible component in turn and average over the remaining claims. The prefix includes 132 eligible check components and the full training set includes 144.

\begin{table*}[htbp]
\centering\small
\begin{tabular}{lrlrrrrr}
\toprule
Group & $k$ & Metric & Claim & Omit largest & Equal comp. & Delete min. & Delete max.\\\midrule
all & 5 & D & 0.07113 & 0.03913 & 0.03149 & 0.03913 & 0.07144\\
all & 5 & S & 0.01372 & -0.01837 & -0.02823 & -0.01837 & 0.01393\\
all & 5 & C & 0.02257 & -0.01177 & -0.02289 & -0.01177 & 0.02280\\
all & 5 & W & 0.02257 & -0.01177 & -0.02289 & -0.01177 & 0.02280\\
all & 50 & D & 0.08917 & 0.05372 & 0.04493 & 0.05372 & 0.08952\\
all & 50 & S & 0.02700 & 0.00111 & -0.00671 & 0.00111 & 0.02728\\
all & 50 & C & 0.04105 & 0.01066 & 0.00118 & 0.01066 & 0.04134\\
all & 50 & W & 0.04105 & 0.01066 & 0.00118 & 0.01066 & 0.04134\\
fit & 5 & D & 0.07204 & 0.03637 & 0.02830 & 0.03637 & 0.07233\\
fit & 5 & S & 0.01574 & -0.01564 & -0.02557 & -0.01564 & 0.01596\\
fit & 5 & C & 0.02459 & -0.00953 & -0.02082 & -0.00953 & 0.02484\\
fit & 5 & W & 0.02459 & -0.00953 & -0.02082 & -0.00953 & 0.02484\\
fit & 50 & D & 0.09165 & 0.05796 & 0.04923 & 0.05796 & 0.09201\\
fit & 50 & S & 0.02922 & 0.00627 & -0.00289 & 0.00627 & 0.02952\\
fit & 50 & C & 0.04341 & 0.01543 & 0.00461 & 0.01543 & 0.04371\\
fit & 50 & W & 0.04341 & 0.01543 & 0.00461 & 0.01543 & 0.04371\\
check & 5 & D & 0.05128 & 0.05268 & 0.04552 & 0.04282 & 0.05806\\
check & 5 & S & -0.03038 & -0.03063 & -0.03995 & -0.03717 & -0.02658\\
check & 5 & C & -0.02164 & -0.02164 & -0.03196 & -0.02890 & -0.01762\\
check & 5 & W & -0.02164 & -0.02164 & -0.03196 & -0.02890 & -0.01762\\
check & 50 & D & 0.03505 & 0.02716 & 0.02603 & 0.02716 & 0.04063\\
check & 50 & S & -0.02167 & -0.02491 & -0.02352 & -0.02519 & -0.01656\\
check & 50 & C & -0.01040 & -0.01536 & -0.01392 & -0.01536 & -0.00526\\
check & 50 & W & -0.01040 & -0.01536 & -0.01392 & -0.01536 & -0.00526\\
\bottomrule\end{tabular}
\caption{Mean MiniLM minus BM25 differences under alternative weighting rules. The last two columns give the smallest and largest means after omitting one component at a time. These extrema describe sensitivity within the collection.}
\label{tab:appendix-14}
\end{table*}

\begin{figure*}[htbp]\centering\includegraphics[width=\textwidth]{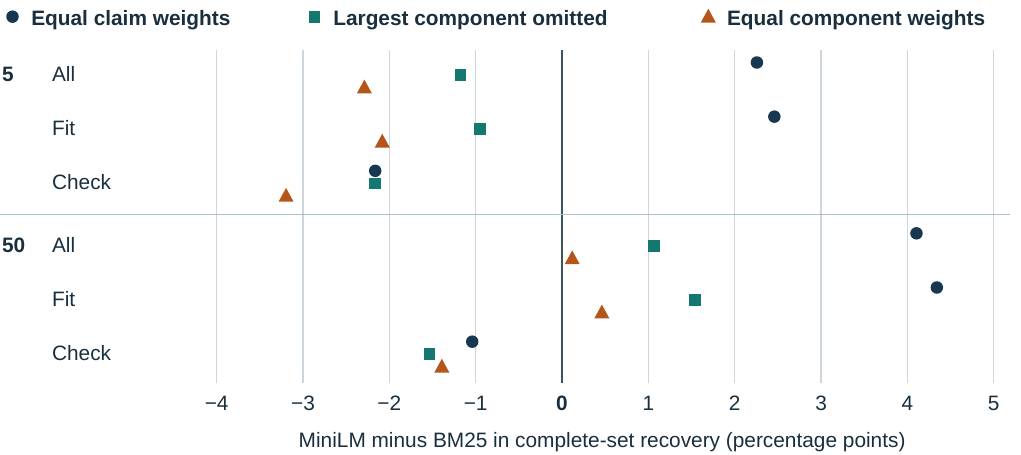}\caption{Mean differences in complete-set recovery when claims receive equal weight, when the largest component is omitted, and when components receive equal weight. The left column gives the cutoff in windows.}\label{fig:weighting}\end{figure*}

Figure~\ref{fig:weighting} shows how the weights affect complete-set recovery.

\FloatBarrier
\section{Source availability and cutoff constraints}
\label{sec:availability}
\paragraph{Which evidence is available?}
An earlier inventory located 34,510 of the 34,796 distinct annotated sentences and identified 922 claims with no complete alternative in the corpus. We matched this inventory to the saved rankings to distinguish three reasons for failure. Evidence may be absent from the index, it may require more windows than the budget allows, or the retriever may miss an available set that fits.

We read all 109 data files in the Wikipedia archive and all 145,449 training records. We used original page and sentence IDs, removed repeated references within each alternative, and counted duplicate alternatives only once per claim. A claim remains feasible if any one alternative is available. All non-NEI claims retained a nonempty annotation.

Each of the 34,510 sentences we located had a unique nonblank text. The remaining 286 references pointed to 141 page IDs absent from the identifiable records. One source record had an unreadable page ID. We therefore define absence relative to the identifiable records and the retained indexes.

We matched each sentence to both indexes by page and sentence IDs, source-text hashes, and token intervals. The 34,510 sentences map to 34,511 windows and 34,488 distinct token sequences. We obtained the same minimum window counts from the tokenizer applied to the source text and from the stored indexes, both with and without the largest component.

\paragraph{Minimum requirements.}
For a sentence $a$, let $w(a)$ be the fewest windows needed to cover all its content tokens in a single available occurrence. We never combine parts of different occurrences. Over the available alternatives $E$, the minimum for $C$ is $\min_E |E|$ and the minimum for $W$ is $\min_E\sum_{a\in E}w(a)$. If no complete alternative is available, both minima are undefined. Otherwise, recovery at cutoff $k$ is feasible whenever the relevant minimum is at most $k$. This test considers every indexed window, including windows with a BM25 score of zero.

Only one of the 34,510 sentences requires two windows. All others fit in one. Because the evaluator can choose among alternatives, the minima for $C$ and $W$ still agree for every claim. This agreement concerns what is feasible, independently of what the retrievers actually return. The largest finite minimum is 23, so a budget of 50 accommodates every claim with an available set. Of the 109,810 eligible claims, 108,771 have all alternatives available, 117 have some, and 922 have none. The corpus and both indexes yield the same counts.

\paragraph{Failures and denominators.}
At five windows, the 922 claims with no available set and the 160 that exceed the budget leave 108,728 feasible claims. Both systems succeed on 23,470 of these, BM25 alone on 9,946, MiniLM alone on 12,424, and neither on 62,888. BM25 thus misses 75,312 feasible claims and MiniLM misses 72,834. Each also misses the 1,082 infeasible claims.

In the check subset, 51 claims lack an available set and three exceed the budget. Both retrievers fail on a further 2,218 feasible claims. Restricting the comparison to feasible claims changes the denominator from 4,806 to 4,752 while leaving the net difference at $-104$.

In Tables~\ref{tab:availability-all}--\ref{tab:availability-without}, Missing counts claims with no available set. Slots counts claims for which the shortest available option costs more than $k$ windows. Both, B only, M only, and Neither partition the feasible claims. The same counts apply to $C$ and $W$. Adding the prefix and remainder gives the full counts, although the two subsets share sources. Table~\ref{tab:availability-minimum} gives the distribution of minimum costs. We also calculated page and sentence ceilings for each retriever and minimum window requirements by stratum.

\begin{table*}[htbp]\centering\small
\begin{tabular}{llrrrrrrrrr}\toprule
Scope & Group & $k$ & $n$ & Missing & Slots & Both & B only & M only & Neither & Attainable\\\midrule
full & all & 5 & 109810 & 922 & 160 & 23470 & 9946 & 12424 & 62888 & 108728\\
full & all & 50 & 109810 & 922 & 0 & 45162 & 10345 & 14853 & 38528 & 108888\\
full & fit & 5 & 105004 & 871 & 157 & 22082 & 9321 & 11903 & 60670 & 103976\\
full & fit & 50 & 105004 & 871 & 0 & 42686 & 9780 & 14338 & 37329 & 104133\\
full & check & 5 & 4806 & 51 & 3 & 1388 & 625 & 521 & 2218 & 4752\\
full & check & 50 & 4806 & 51 & 0 & 2476 & 565 & 515 & 1199 & 4755\\
prefix & all & 5 & 8766 & 72 & 15 & 1866 & 771 & 972 & 5070 & 8679\\
prefix & all & 50 & 8766 & 72 & 0 & 3578 & 859 & 1202 & 3055 & 8694\\
prefix & fit & 5 & 8379 & 68 & 15 & 1759 & 720 & 940 & 4877 & 8296\\
prefix & fit & 50 & 8379 & 68 & 0 & 3384 & 815 & 1161 & 2951 & 8311\\
prefix & check & 5 & 387 & 4 & 0 & 107 & 51 & 32 & 193 & 383\\
prefix & check & 50 & 387 & 4 & 0 & 194 & 44 & 41 & 104 & 383\\
remainder & all & 5 & 101044 & 850 & 145 & 21604 & 9175 & 11452 & 57818 & 100049\\
remainder & all & 50 & 101044 & 850 & 0 & 41584 & 9486 & 13651 & 35473 & 100194\\
remainder & fit & 5 & 96625 & 803 & 142 & 20323 & 8601 & 10963 & 55793 & 95680\\
remainder & fit & 50 & 96625 & 803 & 0 & 39302 & 8965 & 13177 & 34378 & 95822\\
remainder & check & 5 & 4419 & 47 & 3 & 1281 & 574 & 489 & 2025 & 4369\\
remainder & check & 50 & 4419 & 47 & 0 & 2282 & 521 & 474 & 1095 & 4372\\
\bottomrule\end{tabular}
\caption{All source components. The first two failure categories explain why recovery is infeasible. The next four columns report paired outcomes for feasible claims.}\label{tab:availability-all}\end{table*}

\begin{table*}[htbp]\centering\small
\begin{tabular}{llrrrrrrrrr}\toprule
Scope & Group & $k$ & $n$ & Missing & Slots & Both & B only & M only & Neither & Attainable\\\midrule
full & all & 5 & 83815 & 598 & 149 & 16204 & 6917 & 9701 & 50246 & 83068\\
full & all & 50 & 83815 & 598 & 0 & 32358 & 7685 & 11916 & 31258 & 83217\\
full & fit & 5 & 83815 & 598 & 149 & 16204 & 6917 & 9701 & 50246 & 83068\\
full & fit & 50 & 83815 & 598 & 0 & 32358 & 7685 & 11916 & 31258 & 83217\\
full & check & 5 & 0 & 0 & 0 & 0 & 0 & 0 & 0 & 0\\
full & check & 50 & 0 & 0 & 0 & 0 & 0 & 0 & 0 & 0\\
prefix & all & 5 & 6701 & 49 & 15 & 1279 & 525 & 759 & 4074 & 6637\\
prefix & all & 50 & 6701 & 49 & 0 & 2546 & 644 & 965 & 2497 & 6652\\
prefix & fit & 5 & 6701 & 49 & 15 & 1279 & 525 & 759 & 4074 & 6637\\
prefix & fit & 50 & 6701 & 49 & 0 & 2546 & 644 & 965 & 2497 & 6652\\
prefix & check & 5 & 0 & 0 & 0 & 0 & 0 & 0 & 0 & 0\\
prefix & check & 50 & 0 & 0 & 0 & 0 & 0 & 0 & 0 & 0\\
remainder & all & 5 & 77114 & 549 & 134 & 14925 & 6392 & 8942 & 46172 & 76431\\
remainder & all & 50 & 77114 & 549 & 0 & 29812 & 7041 & 10951 & 28761 & 76565\\
remainder & fit & 5 & 77114 & 549 & 134 & 14925 & 6392 & 8942 & 46172 & 76431\\
remainder & fit & 50 & 77114 & 549 & 0 & 29812 & 7041 & 10951 & 28761 & 76565\\
remainder & check & 5 & 0 & 0 & 0 & 0 & 0 & 0 & 0 & 0\\
remainder & check & 50 & 0 & 0 & 0 & 0 & 0 & 0 & 0 & 0\\
\bottomrule\end{tabular}
\caption{Claims in the largest training component. All belong to fit, so the check rows contain no claims.}\label{tab:availability-giant}\end{table*}

\begin{table*}[htbp]\centering\small
\begin{tabular}{llrrrrrrrrr}\toprule
Scope & Group & $k$ & $n$ & Missing & Slots & Both & B only & M only & Neither & Attainable\\\midrule
full & all & 5 & 25995 & 324 & 11 & 7266 & 3029 & 2723 & 12642 & 25660\\
full & all & 50 & 25995 & 324 & 0 & 12804 & 2660 & 2937 & 7270 & 25671\\
full & fit & 5 & 21189 & 273 & 8 & 5878 & 2404 & 2202 & 10424 & 20908\\
full & fit & 50 & 21189 & 273 & 0 & 10328 & 2095 & 2422 & 6071 & 20916\\
full & check & 5 & 4806 & 51 & 3 & 1388 & 625 & 521 & 2218 & 4752\\
full & check & 50 & 4806 & 51 & 0 & 2476 & 565 & 515 & 1199 & 4755\\
prefix & all & 5 & 2065 & 23 & 0 & 587 & 246 & 213 & 996 & 2042\\
prefix & all & 50 & 2065 & 23 & 0 & 1032 & 215 & 237 & 558 & 2042\\
prefix & fit & 5 & 1678 & 19 & 0 & 480 & 195 & 181 & 803 & 1659\\
prefix & fit & 50 & 1678 & 19 & 0 & 838 & 171 & 196 & 454 & 1659\\
prefix & check & 5 & 387 & 4 & 0 & 107 & 51 & 32 & 193 & 383\\
prefix & check & 50 & 387 & 4 & 0 & 194 & 44 & 41 & 104 & 383\\
remainder & all & 5 & 23930 & 301 & 11 & 6679 & 2783 & 2510 & 11646 & 23618\\
remainder & all & 50 & 23930 & 301 & 0 & 11772 & 2445 & 2700 & 6712 & 23629\\
remainder & fit & 5 & 19511 & 254 & 8 & 5398 & 2209 & 2021 & 9621 & 19249\\
remainder & fit & 50 & 19511 & 254 & 0 & 9490 & 1924 & 2226 & 5617 & 19257\\
remainder & check & 5 & 4419 & 47 & 3 & 1281 & 574 & 489 & 2025 & 4369\\
remainder & check & 50 & 4419 & 47 & 0 & 2282 & 521 & 474 & 1095 & 4372\\
\bottomrule\end{tabular}
\caption{Claims outside the largest training component. The last column counts claims for which the index contains a complete set that fits the budget.}\label{tab:availability-without}\end{table*}

\begin{table}[htbp]\centering\small\begin{tabular}{lr}\toprule Minimum windows & Claims\\\midrule
Unavailable & 922\\
1 & 96149\\
2 & 11026\\
3 & 1148\\
4 & 272\\
5 & 133\\
6 & 63\\
7 & 39\\
8 & 17\\
9 & 16\\
10 & 8\\
11 & 3\\
12 & 1\\
13 & 3\\
14 & 4\\
16 & 4\\
23 & 2\\
\bottomrule\end{tabular}\caption{Minimum number of windows required for each eligible training claim. The distribution is the same for both indexes and for both $C$ and $W$.}\label{tab:availability-minimum}\end{table}

\FloatBarrier
\section{Recomputing the retrieval measures}
To recompute the measures from the rankings, match each claim's annotated alternatives to its two ranked lists. Assign local IDs to pages, sentences, occurrences, and windows, preserving window ID order to resolve ties. The two lists of 50 windows for each of 145,449 claims yield 14,544,900 rank positions. Use these lists to calculate $D$, $S$, $C$, and $W$ for eligible claims at both cutoffs. Match the results to the FEVER training file to recover processing order, component membership, and annotation counts.

For a separate check, use the original Wikipedia files to determine whether each alternative is available and how many windows it requires. To trace local IDs back to source occurrences, the original ranking and index mappings are needed. A fresh retrieval run requires the tokenizer, encoder, and index settings described above.

\FloatBarrier
\section{Rank fusion with five output windows}
\label{sec:fusion}
We fuse rankings for all 145,449 training claims and evaluate set recovery on the 109,810 with annotated evidence. Appendix~\ref{sec:official} reports results for the development set.

\paragraph{When the rule was chosen.}
We chose the rule after comparing BM25 and MiniLM on the training set and before scoring the fused output. In Equation~\ref{eq:rrf}, each retriever contributes 50 windows with equal weight and a rank constant of 60. We compare exact fractions and resolve ties by increasing window ID, treating each occurrence as a separate candidate.

\paragraph{Recovery, losses and annotation strata.}
Tables~\ref{tab:fusion-recovery}--\ref{tab:fusion-joint} group claims by the size of the shortest evidence set but allow any annotated set to count as a success. For every eligible claim, $C$ and $W$ agree across the three top-five rankings, both top-50 lists, and both pooled candidate ceilings.

In the check subset, RRF succeeds on 2,268 of 4,806 claims, compared with 2,013 for BM25 and 1,909 for MiniLM. Against BM25, 473 gains and 218 losses yield $255/4,806=.053059$. Against MiniLM, 537 gains and 178 losses yield $359/4,806=.074698$. We can also compare RRF with the better of the two lists for each claim. RRF recovers 128 claims missed by both lists but loses 394 of the 2,534 recovered by at least one.

Among the 344 claims requiring several sentences, BM25 succeeds on 15, MiniLM on 10, and RRF on 23. Fusion therefore leaves 321 unresolved. The other 4,462 claims have at least one single-sentence alternative. Of these, 3,739 have only one distinct sentence across \emph{all} alternatives.

\paragraph{Choosing a list or choosing individual windows.}
Choosing the better top-five list for each check claim yields 2,534 successes. Allowing the evaluator to mix windows from the two lists raises the ceiling to 2,541. Drawing five windows from the two top-50 lists raises it to 3,566, or 1,298 more than RRF achieves. In ten cases, combining the lists makes a complete set possible even though neither list contains one at depth 50. With access to the entire index, the ceiling reaches 4,752. All four calculations assume that the evaluator knows the annotations.

\paragraph{Why shared candidates are favored.}
The lowest possible score for a shared window, $2/110$, exceeds the highest possible score for a window in only one list, $1/61$. Five shared windows therefore suffice to fill the output, even if a window unique to one list is needed to complete a set. Table~\ref{tab:fusion-shared} separates claims with no shared windows, one to four, and at least five. Only in the last group must all five outputs come from the intersection. Equation~\ref{eq:weights} extends the argument to unequal weights.

\paragraph{Tie and component sensitivity.}
We examined ties after observing 18,734 claims with ties across the fifth position among the 145,449 training claims. We retained every window scoring above the cutoff and enumerated all ways to fill the remaining slots from the tied group. Among eligible check claims, 643 have a tie at the cutoff, yet only 27 can change outcome. Resolving ties separately for each claim yields 2,251--2,278 successes, a gain of 238--265 over BM25. Table~\ref{tab:fusion-ties} also compares four deterministic rules.

Giving each of the 144 eligible check components equal weight yields a difference of $+0.048740$ between RRF and BM25. Omitting each component in turn and averaging over the remaining claims gives a range of $+0.048312$ to $+0.055765$. Table~\ref{tab:fusion-components} reports results for both baselines by minimum set size.

\paragraph{Recomputing fusion from the lists.}
For each claim, we assigned local window IDs that preserve the order of the original IDs in the union. This preserves the tie rule and lets us recompute the fused ranking, the number of shared windows, and the extremes over tie resolutions directly from the saved lists.

\begin{table*}[htbp]
\centering\small
\begin{tabular}{llrrrrrr}
\toprule
Partition & Min. set & $N$ & BM25@5 & MiniLM@5 & RRF@5 & BM25@50 & MiniLM@50\\
\midrule
All & Any & 109,810 & 33,416 & 35,894 & 39,356 & 55,507 & 60,015\\
All & 1 & 96,852 & 33,123 & 35,566 & 38,978 & 54,334 & 58,684\\
All & $\geq2$ & 12,958 & 293 & 328 & 378 & 1,173 & 1,331\\
Fit & Any & 105,004 & 31,403 & 33,985 & 37,088 & 52,466 & 57,024\\
Fit & 1 & 92,390 & 31,125 & 33,667 & 36,733 & 51,337 & 55,730\\
Fit & $\geq2$ & 12,614 & 278 & 318 & 355 & 1,129 & 1,294\\
Check & Any & 4,806 & 2,013 & 1,909 & 2,268 & 3,041 & 2,991\\
Check & 1 & 4,462 & 1,998 & 1,899 & 2,245 & 2,997 & 2,954\\
Check & $\geq2$ & 344 & 15 & 10 & 23 & 44 & 37\\
\bottomrule\end{tabular}
\caption{Training claims with a complete evidence set ($C=W$). We group claims by minimum set size but credit any complete alternative. The first three systems return five windows each. The final two columns show recovery at 50 windows.}
\label{tab:fusion-recovery}
\end{table*}

\begin{table*}[htbp]
\centering\small
\begin{tabular}{llrrrrrrrrr}
\toprule
Part. & Min. & $N$ & Gain B & Loss B & Gain M & Loss M & Either & ${U}_5$ & ${U}_{50}$ & Mixed\\
\midrule
All & Any & 109810 & 9418 & 3478 & 9062 & 5600 & 45840 & 45967 & 70623 & 263\\
All & 1 & 96852 & 9233 & 3378 & 8888 & 5476 & 45325 & 45327 & 68496 & 12\\
All & $\geq2$ & 12958 & 185 & 100 & 174 & 124 & 515 & 640 & 2127 & 251\\
Fit & Any & 105004 & 8945 & 3260 & 8525 & 5422 & 43306 & 43426 & 67057 & 253\\
Fit & 1 & 92390 & 8771 & 3163 & 8365 & 5299 & 42810 & 42812 & 64996 & 12\\
Fit & $\geq2$ & 12614 & 174 & 97 & 160 & 123 & 496 & 614 & 2061 & 241\\
Check & Any & 4806 & 473 & 218 & 537 & 178 & 2534 & 2541 & 3566 & 10\\
Check & 1 & 4462 & 462 & 215 & 523 & 177 & 2515 & 2515 & 3500 & 0\\
Check & $\geq2$ & 344 & 11 & 3 & 14 & 1 & 19 & 26 & 66 & 10\\
\bottomrule\end{tabular}
\caption{Gains and losses from replacing BM25 (B) or MiniLM (M) with RRF at five windows ($C=W$). Either counts claims recovered by at least one original top-five list. $U_5$ and $U_{50}$ give the best possible counts when choosing five windows from the two lists pooled at depths 5 and 50, respectively. Mixed counts successes under $U_{50}$ that require windows from both lists.}
\label{tab:fusion-paired}
\end{table*}

\begin{table*}[htbp]
\centering\small
\begin{tabular}{llrrrrrrrrr}
\toprule
Part. & Min. & $N$ & 000 & 001 & 010 & 011 & 100 & 101 & 110 & 111\\
\midrule
All & Any & 109810 & 61409 & 2561 & 5567 & 6857 & 3445 & 6501 & 33 & 23437\\
All & 1 & 96852 & 49053 & 2474 & 5443 & 6759 & 3345 & 6414 & 33 & 23331\\
All & $\geq2$ & 12958 & 12356 & 87 & 124 & 98 & 100 & 87 & 0 & 106\\
Fit & Any & 105004 & 59265 & 2433 & 5391 & 6512 & 3229 & 6092 & 31 & 22051\\
Fit & 1 & 92390 & 47226 & 2354 & 5268 & 6417 & 3132 & 6011 & 31 & 21951\\
Fit & $\geq2$ & 12614 & 12039 & 79 & 123 & 95 & 97 & 81 & 0 & 100\\
Check & Any & 4806 & 2144 & 128 & 176 & 345 & 216 & 409 & 2 & 1386\\
Check & 1 & 4462 & 1827 & 120 & 175 & 342 & 213 & 403 & 2 & 1380\\
Check & $\geq2$ & 344 & 317 & 8 & 1 & 3 & 3 & 6 & 0 & 6\\
\bottomrule\end{tabular}
\caption{Joint outcomes at five windows ($C=W$). The three digits denote success (1) or failure (0) for BM25, MiniLM, and RRF, in that order. Each row sums to $N$.}
\label{tab:fusion-joint}
\end{table*}

\begin{table*}[htbp]
\centering\small
\begin{tabular}{llrrrrrrrrr}
\toprule
Part. & Min. & $N$ & Tied & Changes & ID up & ID down & B first & M first & Worst & Best\\
\midrule
All & Any & 109810 & 13498 & 506 & 39356 & 39344 & 39335 & 39365 & 39097 & 39603\\
All & 1 & 96852 & 11594 & 502 & 38978 & 38968 & 38959 & 38987 & 38722 & 39224\\
All & $\geq2$ & 12958 & 1904 & 4 & 378 & 376 & 376 & 378 & 375 & 379\\
Fit & Any & 105004 & 12855 & 479 & 37088 & 37083 & 37070 & 37101 & 36846 & 37325\\
Fit & 1 & 92390 & 10995 & 475 & 36733 & 36730 & 36717 & 36746 & 36494 & 36969\\
Fit & $\geq2$ & 12614 & 1860 & 4 & 355 & 353 & 353 & 355 & 352 & 356\\
Check & Any & 4806 & 643 & 27 & 2268 & 2261 & 2265 & 2264 & 2251 & 2278\\
Check & 1 & 4462 & 599 & 27 & 2245 & 2238 & 2242 & 2241 & 2228 & 2255\\
Check & $\geq2$ & 344 & 44 & 0 & 23 & 23 & 23 & 23 & 23 & 23\\
\bottomrule\end{tabular}
\caption{Sensitivity to ties at fifth place ($C=W$). Tied counts claims with a tie across the cutoff. Changes counts those whose outcome depends on the tie rule. ID up and ID down use increasing and decreasing window IDs. B first and M first favor the better original rank under BM25 and MiniLM, respectively. Worst and Best resolve each tie separately to minimize or maximize total recovery.}
\label{tab:fusion-ties}
\end{table*}

\begin{table*}[htbp]
\centering\small
\begin{tabular}{llrrrrl}
\toprule
Min. set & Baseline & $N$ & Components & Claim mean & Equal comp. & Delete one comp.\\
\midrule
Any & BM25 & 4806 & 144 & 0.053059 & 0.048740 & [0.048312, 0.055765]\\
Any & MiniLM & 4806 & 144 & 0.074698 & 0.080695 & [0.071158, 0.077247]\\
1 & BM25 & 4462 & 144 & 0.055356 & 0.050319 & [0.050147, 0.058266]\\
1 & MiniLM & 4462 & 144 & 0.077544 & 0.082055 & [0.073763, 0.080236]\\
$\geq2$ & BM25 & 344 & 89 & 0.023256 & 0.026110 & [0.017595, 0.026706]\\
$\geq2$ & MiniLM & 344 & 89 & 0.037791 & 0.047378 & [0.029326, 0.042169]\\
\bottomrule\end{tabular}
\caption{Differences in recovery rates in the check subset (RRF minus baseline, in proportions). The last column gives the range when each component is omitted in turn.}
\label{tab:fusion-components}
\end{table*}

\begin{table*}[htbp]
\centering\small
\begin{tabular}{llrrrrllrr}
\toprule
Part. & Shared & $N$ & B@5 & M@5 & R@5 & B gain/loss & M gain/loss & Slots & No set\\
\midrule
All & 0 & 3330 & 340 & 232 & 453 & 181/68 & 277/56 & 0 & 68\\
All & 1-4 & 24479 & 7522 & 7012 & 9267 & 2380/635 & 2886/631 & 64064 & 635\\
All & 5+ & 82001 & 25554 & 28650 & 29636 & 6857/2775 & 5899/4913 & 410005 & 1972\\
Fit & 0 & 3204 & 322 & 220 & 431 & 170/61 & 265/54 & 0 & 61\\
Fit & 1-4 & 23211 & 6937 & 6481 & 8578 & 2236/595 & 2691/594 & 60745 & 595\\
Fit & 5+ & 78589 & 24144 & 27284 & 28079 & 6539/2604 & 5569/4774 & 392945 & 1855\\
Check & 0 & 126 & 18 & 12 & 22 & 11/7 & 12/2 & 0 & 7\\
Check & 1-4 & 1268 & 585 & 531 & 689 & 144/40 & 195/37 & 3319 & 40\\
Check & 5+ & 3412 & 1410 & 1366 & 1557 & 318/171 & 330/139 & 17060 & 117\\
\bottomrule\end{tabular}
\caption{Training claims grouped by the number of windows common to both top-50 lists ($C=W$). Gains and losses compare RRF with BM25 or MiniLM. Slots counts shared windows among the five outputs per claim, summed over claims. No set counts BM25 successes lost by RRF for which no choice of up to five shared windows suffices.}
\label{tab:fusion-shared}
\end{table*}

\FloatBarrier

\clearpage
\section{Evaluation on the public development set}
\label{sec:official}
\paragraph{Release and chronology.}
The \href{https://fever.ai/dataset/fever.html}{FEVER dataset page} identifies \texttt{shared\_task\_dev} as the union of the original development and test sets. We retained all 19,998 claims in file order, including 13,332 with evidence and 6,666 labeled NEI. The query file contains 1,530,640 bytes (SHA-256 \nolinkurl{acda01ae5ee7e75c73909a665f465cec20704ea26e9d676cd7423ff2c8ab0e8b}). The annotation file contains 4,349,935 bytes (SHA-256 \nolinkurl{e89865bfe1b4dd054e03dd57d7241a6fde24862905f31117cf0cd719f7c78df7}).

After analyzing the training set, we fixed the retrieval settings, fusion constant, output budget, and reporting groups. We recorded the rankings and fifth-place ties before joining the annotations. We applied the same tie analysis that we had developed after inspecting the training results.

\paragraph{Retrieval settings.}
We used the corpus and scoring rules in Section~\ref{sec:methods}. For every query, BM25 returned 50 windows with positive scores. MiniLM scored all 23,730,328 distinct vectors and assigned each score to the corresponding windows. Every query fit in one window. We encoded batches of 128 queries padded to 256 tokens. On an RTX 5090, we used PyTorch 2.7.1, CUDA 12.8, Transformers 4.53.2, and Tokenizers 0.21.4 with deterministic FP32 operations, disabling TF32 and autocast.

A second implementation checked the saved rankings and recomputed the outcomes for all 19,998 claims. We also repeated the full search for three control queries from each release using the same document vectors.

\paragraph{Overlap with training.}
No claim ID occurs in both releases. After NFKC normalization, case folding, and whitespace normalization, three development claims match training claims. All three systems succeed on one and fail on the other two at five windows. Removing them would change the denominator but leave every paired net count unchanged. The development set itself contains 337 groups of repeated claim texts. Among eligible claims, 4,499 share an annotated page with training and 8,833 do not. We construct the development graph separately.

We first measured $C$ and $W$, which agreed on every evaluated outcome. We later scored $D$ and $S$ on the same rankings. Tables~\ref{tab:dev-recovery}--\ref{tab:dev-ties} report the overall results and ten overlapping subgroups. Grouping claims by the size of the smallest set leaves every annotated alternative eligible for scoring.

\paragraph{Observed recovery and candidate ceilings.}
At five windows, BM25, MiniLM, and RRF succeed on 4,879, 5,038, and 5,705 claims, respectively. RRF gains 1,281 successes and loses 455 relative to BM25. Against MiniLM, it gains 1,319 and loses 652. For the 1,204 claims requiring at least two sentences, RRF succeeds on 41 and misses 1,163.

At least one of the two original top-five lists succeeds on 6,448 claims. Allowing an evaluator who knows the annotations to select five windows across the two lists raises this count to 6,471. Extending each input list to 50 raises the ceiling to 9,189. In 26 of these cases, the evaluator must combine windows from both lists because neither list alone contains a complete set.

Among eligible claims, 2,026 have a tie at the fifth position. The outcome depends on the tie rule for 78 of them. Resolving each tie to minimize or maximize recovery yields 5,662 to 5,740 successes, a net gain of 783 to 861 over BM25.

\paragraph{Checks on the saved rankings.}
We used the two ranked lists, annotated alternatives, occurrence requirements, and page and text overlap indicators to recompute the results. Local IDs preserved the order used to break ties. We checked the resulting fusion scores, claim outcomes, and extremes over tie resolutions against the stored results.

\paragraph{Page and sentence recall.}
We traced each window to its source occurrence and page ID. A window earns credit toward $D$ if it lies on an annotated page and toward $S$ if it covers any part of an annotated sentence. We used the same 13,332 eligible claims for both measures and evaluated RRF only at its original cutoff of five. Table~\ref{tab:dev-units} distinguishes the number of distinct annotated sentences from the size of the shortest alternative and also reports results by page overlap with training.

We checked three cases against the Wikipedia snapshot and the released claims. In the first, only RRF succeeded. In the second, only BM25 succeeded. In the third, a complete set required windows from both top-50 lists.

\begin{table*}[htbp]
\centering\small
\begin{tabular}{lrrrrrr}
\toprule
Stratum & $N$ & B@5 & M@5 & R@5 & B@50 & M@50\\
\midrule
All & 13332 & 4879 & 5038 & 5705 & 7570 & 7821\\
Min. 1 & 12128 & 4857 & 5006 & 5664 & 7463 & 7690\\
Min. $\geq2$ & 1204 & 22 & 32 & 41 & 107 & 131\\
Shared page & 4499 & 1268 & 1440 & 1559 & 2158 & 2353\\
No shared page & 8833 & 3611 & 3598 & 4146 & 5412 & 5468\\
Min. 1, shared & 3830 & 1260 & 1424 & 1543 & 2121 & 2296\\
Min. 1, no shared & 8298 & 3597 & 3582 & 4121 & 5342 & 5394\\
Min. $\geq2$, shared & 669 & 8 & 16 & 16 & 37 & 57\\
Min. $\geq2$, no shared & 535 & 14 & 16 & 25 & 70 & 74\\
Text seen & 3 & 1 & 1 & 1 & 3 & 3\\
Text unseen & 13329 & 4878 & 5037 & 5704 & 7567 & 7818\\
\bottomrule\end{tabular}
\caption{Development claims with complete evidence ($C=W$) under BM25 (B), MiniLM (M), and RRF (R). Min. denotes the size of the smallest annotated set. Shared page indicates an annotated page in common with training. Text seen indicates a normalized claim matching a training claim. The groups overlap.}
\label{tab:dev-recovery}
\end{table*}

\begin{table*}[htbp]
\centering\small
\begin{tabular}{lrrrrrrrrr}
\toprule
Stratum & $N$ & Gain B & Loss B & Gain M & Loss M & Either & $U_5$ & $U_{50}$ & Mixed\\
\midrule
All & 13332 & 1281 & 455 & 1319 & 652 & 6448 & 6471 & 9189 & 26\\
Min. 1 & 12128 & 1256 & 449 & 1298 & 640 & 6402 & 6402 & 8990 & 1\\
Min. $\geq2$ & 1204 & 25 & 6 & 21 & 12 & 46 & 69 & 199 & 25\\
Shared page & 4499 & 422 & 131 & 345 & 226 & 1811 & 1816 & 2775 & 13\\
No shared page & 8833 & 859 & 324 & 974 & 426 & 4637 & 4655 & 6414 & 13\\
Min. 1, shared & 3830 & 412 & 129 & 340 & 221 & 1790 & 1790 & 2690 & 0\\
Min. 1, no shared & 8298 & 844 & 320 & 958 & 419 & 4612 & 4612 & 6300 & 1\\
Min. $\geq2$, shared & 669 & 10 & 2 & 5 & 5 & 21 & 26 & 85 & 13\\
Min. $\geq2$, no shared & 535 & 15 & 4 & 16 & 7 & 25 & 43 & 114 & 12\\
Text seen & 3 & 0 & 0 & 0 & 0 & 1 & 1 & 3 & 0\\
Text unseen & 13329 & 1281 & 455 & 1319 & 652 & 6447 & 6470 & 9186 & 26\\
\bottomrule\end{tabular}
\caption{Gains and losses from fusion at five windows on the development set ($C=W$). Either counts successes by at least one original top-five list. $U_5$ and $U_{50}$ give the ceilings when the evaluator can choose five windows across both lists at depths 5 and 50, respectively. Mixed counts successes under $U_{50}$ that require both lists.}
\label{tab:dev-paired}
\end{table*}

\begin{table*}[htbp]
\centering\small
\begin{tabular}{lrrrrrrrrr}
\toprule
Stratum & $N$ & 000 & 001 & 010 & 011 & 100 & 101 & 110 & 111\\
\midrule
All & 13332 & 6526 & 358 & 646 & 923 & 449 & 961 & 6 & 3463\\
Min. 1 & 12128 & 5381 & 345 & 634 & 911 & 443 & 953 & 6 & 3455\\
Min. $\geq2$ & 1204 & 1145 & 13 & 12 & 12 & 6 & 8 & 0 & 8\\
Shared page & 4499 & 2583 & 105 & 226 & 317 & 131 & 240 & 0 & 897\\
No shared page & 8833 & 3943 & 253 & 420 & 606 & 318 & 721 & 6 & 2566\\
Min. 1, shared & 3830 & 1937 & 103 & 221 & 309 & 129 & 237 & 0 & 894\\
Min. 1, no shared & 8298 & 3444 & 242 & 413 & 602 & 314 & 716 & 6 & 2561\\
Min. $\geq2$, shared & 669 & 646 & 2 & 5 & 8 & 2 & 3 & 0 & 3\\
Min. $\geq2$, no shared & 535 & 499 & 11 & 7 & 4 & 4 & 5 & 0 & 5\\
Text seen & 3 & 2 & 0 & 0 & 0 & 0 & 0 & 0 & 1\\
Text unseen & 13329 & 6524 & 358 & 646 & 923 & 449 & 961 & 6 & 3462\\
\bottomrule\end{tabular}
\caption{Joint outcomes on the development set at five windows ($C=W$). The digits indicate success (1) or failure (0) for BM25, MiniLM, and RRF, respectively. Each row sums to $N$.}
\label{tab:dev-joint}
\end{table*}

\begin{table*}[htbp]
\centering\small
\begin{tabular}{lrrrrrr}
\toprule
Stratum & $N$ & Tied & Changes & Worst & Primary & Best\\
\midrule
All & 13332 & 2026 & 78 & 5662 & 5705 & 5740\\
Min. 1 & 12128 & 1812 & 73 & 5623 & 5664 & 5696\\
Min. $\geq2$ & 1204 & 214 & 5 & 39 & 41 & 44\\
Shared page & 4499 & 729 & 30 & 1543 & 1559 & 1573\\
No shared page & 8833 & 1297 & 48 & 4119 & 4146 & 4167\\
Min. 1, shared & 3830 & 613 & 28 & 1528 & 1543 & 1556\\
Min. 1, no shared & 8298 & 1199 & 45 & 4095 & 4121 & 4140\\
Min. $\geq2$, shared & 669 & 116 & 2 & 15 & 16 & 17\\
Min. $\geq2$, no shared & 535 & 98 & 3 & 24 & 25 & 27\\
Text seen & 3 & 0 & 0 & 1 & 1 & 1\\
Text unseen & 13329 & 2026 & 78 & 5661 & 5704 & 5739\\
\bottomrule\end{tabular}
\caption{Effect of ties at fifth place on development results ($C=W$). Tied counts claims with a tie across the cutoff and Changes counts those whose outcome can vary. Primary favors the lower window ID. Worst and Best resolve each tie to minimize or maximize total recovery.}
\label{tab:dev-ties}
\end{table*}

\begin{table*}[htbp]
\centering
\small
\begin{tabular}{lrrrrrr}
\toprule
Dev stratum & $k$ & $n$ & $\Delta D$ & $\Delta S$ & $\Delta C$ & $\Delta W$ \\
\midrule
All & 5 & 13,332 & +5.96 & +0.71 & +1.19 & +1.19 \\
All & 50 & 13,332 & +5.46 & +1.44 & +1.88 & +1.88 \\
One distinct annotation & 5 & 9,766 & +5.63 & +0.19 & +0.19 & +0.19 \\
One distinct annotation & 50 & 9,766 & +4.82 & +0.34 & +0.34 & +0.34 \\
Several distinct annotations & 5 & 3,566 & +6.86 & +2.10 & +3.93 & +3.93 \\
Several distinct annotations & 50 & 3,566 & +7.20 & +4.47 & +6.11 & +6.11 \\
Shortest alternative: one & 5 & 12,128 & +5.87 & +0.67 & +1.23 & +1.23 \\
Shortest alternative: one & 50 & 12,128 & +5.28 & +1.42 & +1.87 & +1.87 \\
Shortest alternative: several & 5 & 1,204 & +6.88 & +1.08 & +0.83 & +0.83 \\
Shortest alternative: several & 50 & 1,204 & +7.31 & +1.63 & +1.99 & +1.99 \\
Shares a training page & 5 & 4,499 & +9.69 & +3.05 & +3.82 & +3.82 \\
Shares a training page & 50 & 4,499 & +8.95 & +3.36 & +4.33 & +4.33 \\
No shared training page & 5 & 8,833 & +4.06 & -0.49 & -0.15 & -0.15 \\
No shared training page & 50 & 8,833 & +3.68 & +0.46 & +0.63 & +0.63 \\
\bottomrule
\end{tabular}
\caption{Mean differences on the development set (MiniLM minus BM25, in percentage points). Annotation count refers to distinct sentences across all sets. The shortest alternative counts only the sentences needed for one sufficient set. Each grouping partitions the same 13,332 claims.}
\label{tab:dev-units}
\end{table*}

\FloatBarrier

\clearpage
\section{Cross-encoder reranking of a fixed candidate pool}
\label{sec:reranker}

\paragraph{Model and inputs.}
We used the frozen \href{https://huggingface.co/cross-encoder/ms-marco-MiniLM-L6-v2}{MS MARCO MiniLM-L6-v2} cross-encoder, revision \nolinkurl{233902d25c440f23af6f7d6e94d2946bac0bee0a}. We paired each claim with each of the first 50 windows returned by RRF, omitting page titles. We padded on the right and truncated pairs exceeding 512 tokens from the right, starting with the longer sequence. We ran batches of 64 in FP32 using PyTorch 2.7.1 and CUDA 12.8 with TF32 disabled.

\paragraph{Batch selection.}
We sorted the 19,998 claims by the SHA-256 digest of the UTF-8 string \texttt{fever-crossencoder-v1:} followed by the decimal claim ID. We scored the first 512 claims on an A40 and the remaining 19,486 on an RTX 5090 with identical settings (Table~\ref{tab:reranker-device}). Each claim contributes once to the pooled results.

\begin{table*}[htbp]
\centering
\begin{tabular}{lrrrrr}
\toprule
Batch & Input claims & Eligible & RRF & Rerank & Five-window ceiling \\
\midrule
A40 & 512 & 344 & 152 & 202 & 218 \\
RTX 5090 & 19,486 & 12,988 & 5,553 & 7,722 & 8,424 \\
Pooled & 19,998 & 13,332 & 5,705 & 7,924 & 8,642 \\
\bottomrule
\end{tabular}
\caption{Successes by batch. The ceiling assumes the best choice of five from 50 candidates. Both measures agree ($C=W$).}
\label{tab:reranker-device}
\end{table*}

\paragraph{Ceilings and ties.}
For $C$, each required sentence costs one matching window. For $W$, it costs the fewest windows covering a complete occurrence. Both criteria yield the same five-window ceiling for every claim. We broke ties at ranks five and six (467 of 13,332 claims) by increasing window ID.

\begin{table*}[htbp]
\centering
\begin{tabular}{lrrrr}
\toprule
Shortest alternative & Both & RRF only & Rerank only & Neither \\
\midrule
All & 5,593 & 112 & 2,331 & 5,296 \\
One sentence & 5,560 & 104 & 2,281 & 4,183 \\
Two or more & 33 & 8 & 50 & 1,113 \\
\bottomrule
\end{tabular}
\caption{Paired outcomes for 13,332 eligible claims grouped by minimum set size ($C=W$).}
\label{tab:reranker-paired}
\end{table*}

\paragraph{Shared-source sensitivity.}
The 19,998 development claims form 7,549 components under the rule in Section~\ref{sec:methods}. Of these, 1,042 contain eligible claims. The gain in $W$ is 16.64 points with equal claim weights, 15.90 with equal component weights, and 16.65 without the largest component (133 eligible claims). Matching outcomes by row and omitting each component in turn gives gains of 16.49--16.69 points.

\clearpage
\raggedbottom
\section{Verdict accuracy under a fixed window selection rule}
\label{sec:verdict}

\paragraph{Design and scope.}
We selected 1,536 of the 19,998 development claims for a pilot by sorting claim IDs by SHA-256 without using labels. After inspecting the pilot, including NEI results and the one- versus five-window comparison, we fixed the model, inputs, and rule for the remaining 18,462 claims. These form the primary comparison in Table~\ref{tab:verdict}. The two batches of 9,231 claims each may share topics and pages.

\paragraph{Model and window selection.}
We used the frozen \href{https://huggingface.co/cross-encoder/nli-deberta-v3-base/blob/6c749ce3425cd33b46d187e45b92bbf96ee12ec7/README.md}{NLI DeBERTa-v3-base} model, revision \nolinkurl{6c749ce3425cd33b46d187e45b92bbf96ee12ec7}, trained on SNLI and MultiNLI. Each input paired a single Wikipedia window as the premise with the complete claim as the hypothesis. We omitted page titles.

We compute softmax probabilities $p_c,p_e,p_n$ for contradiction, entailment, and neutrality. Of the first $k\in\{1,5\}$ windows, we select the one maximizing $\max(p_c,p_e)-p_n$, breaking ties by rank. Its most probable class determines the verdict (ties by class index). Contradiction, entailment, and neutrality map to REFUTES, SUPPORTS, and NEI, respectively.

We score each claim--window pair once, reuse the first prediction in both conditions, and join labels and evidence annotations after saving predictions.

\paragraph{Inference.}
All pairs fit the 512-token limit. We used dynamic padding and batches of 64 with the same software and numerical precision as in Appendix~\ref{sec:reranker}. Both devices agreed on the selected windows and labels for four pilot controls excluded from the remainder counts.

\begin{table*}[t]
\centering
\small
\setlength{\tabcolsep}{4pt}
\begin{tabular}{lrrrrrrrr}
\toprule
Scope & $n$ & RRF1 & CE1 & RRF5 & CE5 & Gain & Loss & $\Delta$ (pp) \\
\midrule
Pilot & 1,536 & 866 & 929 & 836 & 881 & 144 & 99 & +2.93 \\
Remainder & 18,462 & 10,421 & 11,490 & 9,946 & 10,313 & 1,592 & 1,225 & +1.99 \\
Full dev & 19,998 & 11,287 & 12,419 & 10,782 & 11,194 & 1,736 & 1,324 & +2.06 \\
Remainder SUP & 6,124 & 3,030 & 4,255 & 3,131 & 3,695 & 901 & 337 & +9.21 \\
Remainder REF & 6,164 & 3,765 & 4,399 & 5,461 & 5,546 & 315 & 230 & +1.38 \\
Remainder NEI & 6,174 & 3,626 & 2,836 & 1,354 & 1,072 & 376 & 658 & -4.57 \\
Full SUP & 6,666 & 3,272 & 4,602 & 3,411 & 4,021 & 980 & 370 & +9.15 \\
Full REF & 6,666 & 4,095 & 4,774 & 5,917 & 6,013 & 341 & 245 & +1.44 \\
Full NEI & 6,666 & 3,920 & 3,043 & 1,454 & 1,160 & 415 & 709 & -4.41 \\
\bottomrule
\end{tabular}

\caption{Counts of correct verdicts. RRF and CE denote the fused and reranked lists. The suffix indicates how many windows the rule considers. Gain, Loss, and $\Delta$ compare CE5 with RRF5. SUP, REF, and NEI indicate the reference class. Full dev combines the pilot and the remainder.}
\label{tab:verdict}
\end{table*}

\paragraph{Denominators and interpretation.}
After the pilot, reranking at five windows corrects 1,592 verdicts and introduces 1,225 errors. Including the pilot gives 1,736 corrections and 1,324 errors. The 6,666 NEI claims enter only the verdict analysis. Among them, considering five reranked windows instead of one reduces correct verdicts from 3,043 to 1,160.

\clearpage
\section{Recalculating the main contrasts}
\label{sec:checks}
This Python 3 code uses counts from Tables~\ref{tab:availability-giant}, \ref{tab:availability-without}, \ref{tab:dev-recovery}, \ref{tab:fusion-main}, \ref{tab:intersection-main}, \ref{tab:reranker-main}, \ref{tab:reranker-paired}, and~\ref{tab:verdict}. It computes the crossover weight in Equation~\ref{eq:weight}, checks the interval in Equation~\ref{eq:weights}, and partitions failures using Equation~\ref{eq:loss}. The final three lines of output report failure counts, the percentage of eligible claims feasible in the retained pool, and the percentage of feasible claims recovered.
\begingroup\small
\begin{verbatim}
from fractions import Fraction as F

# Net recovery gains inside and outside the largest component
inside, outside = F(2784, 83815), F(-306, 25995)
p = -outside / (inside - outside)
assert p * inside + (1-p) * outside == 0
print(round(float(p), 5), 2784 - 306)

# Public development: shared training page, then no shared page
for b, m in [(1268, 1440), (3611, 3598),
             (2158, 2353), (5412, 5468)]:
    print(m - b)

# Strict separation interval and losses among shared windows
L, c = 50, 60
lo, hi = F(L-1, c+L), F(c+1, c+L)
print(lo, hi, 2775 - 1972)
for a in [F(9,20), F(1,2), F(11,20)]:
    assert lo < a < hi
    assert F(1,c+L) > max(a,1-a)/(c+1)
assert 33416 + 9418 - 3478 == 39356

# Eligible, recovered, retained-pool ceiling, union ceiling
for n, y, h, u in [(13332,7924,8642,9189),
                   (12128,7841,8472,8990),
                   (1204,83,170,199)]:
    loss = (h-y, u-h, n-u)
    assert min(loss) >= 0 and sum(loss) == n-y
    print(loss, round(100*h/n,1), round(100*y/h,1))
assert 5705 + 2331 - 112 == 7924
assert (6013-4774)+(4021-4602)+(1160-3043) == 11194-12419
\end{verbatim}
\endgroup

\clearpage
\bibliography{references}
\end{document}